\documentclass[journal]{IEEEtran}

\usepackage{amsmath,amssymb,mathtools,amsthm}
\usepackage{graphicx}
\usepackage{bm}
\usepackage{booktabs}
\usepackage{url}
\usepackage{xcolor}
\usepackage{tikz}
\usetikzlibrary{arrows.meta}
\usepackage[hidelinks]{hyperref}
\colorlet{revcolor}{black}
\newcommand{\rev}[1]{{\color{revcolor}#1}}
\newenvironment{revised}{\color{revcolor}}{}

\newtheorem{theorem}{Theorem}

\newtheorem{proposition}{Proposition}
\newcommand{\CN}{\mathcal{CN}}
\newcommand{\CW}{\mathcal{CW}}
\newcommand{\diag}{\operatorname{diag}}
\newcommand{\Diag}{\operatorname{Diag}}
\newcommand{\Prob}{\Pr}

\title{Exact Outage Analysis of\\Slow Fluid Antenna Multiple Access via Complex Wishart Diagonal Distributions}

\author{
Gustavo Fraidenraich, 
Thales Wulfert Cabral, and 
Kai-Kit Wong, \IEEEmembership{Fellow,~IEEE}
\vspace{-9mm}

\thanks{This work has been submitted to the IEEE for possible publication. Copyright may be transferred without notice, after which this version may no longer be accessible.}
\thanks{\rev{This work was supported in part by the S\~ao Paulo Research Foundation (FAPESP), Brazil, under Grant 2025/09539-7.}}
\thanks{G. Fraidenraich and T. W. Cabral are with the School of Electrical and Computer Engineering, University of Campinas (UNICAMP), Campinas, SP, Brazil.}%
\thanks{K. K. Wong is with the Department of Electronic and Electrical Engineering, University College London, London, United Kingdom, and also with the Department of Electronic Engineering, Kyung Hee University, Yongin-si, Gyeonggi-do 17104, Republic of Korea (e-mail: kai-kit.wong@ucl.ac.uk).}
}

\begin{document}
\maketitle

\begin{abstract}
Slow fluid antenna multiple access (FAMA) exploits spatial fluctuations of the desired and interfering channels over a given spatial aperture and selects the port that maximizes the channel's signal-to-interference ratio (SIR). In contrast to existing approximate analysis, this paper develops an exact covariance-domain framework in which the complete prescribed pairwise spatial covariance matrix is retained while the powers of $U-1$ independent co-channel interferers are explicitly accounted for, where $U$ is the number of users per channel use. Under Rayleigh fading and in the interference-limited regime, the desired powers form the diagonal of a rank-one complex Wishart matrix, while the sum-interference powers form the diagonal of an independent complex Wishart matrix with $U-1$ degrees of freedom (DoF). Using the Laguerre-series representation of complex Wishart diagonal distributions with a new scalar coupling integral, the original $N$-dimensional outage probability integral (where $N$ is the number of ports) is converted into a double series whose terms factor into products of closed-form univariate functions. The scalar coupling integral is obtained both as a finite double sum and as a terminating Appell $F_2$ function. \rev{The sum over the interference terms is then carried out in closed form, which leaves a single series with a guaranteed bound on the truncation error.} Unlike previous results, the proposed formulation permits any arbitrary positive-definite spatial correlation structure and retains the prescribed spatial covariance matrix for exact outage performance analysis. Our framework recovers the single-port, independent-port, and fully correlated results. Numerical results under the Jakes' covariance matrix corroborate the analytical series and illustrate the effects of aperture size, port density, and the number of users. Moreover, we investigate the fixed-aperture dense-port regime under exponential spatial correlation, deriving an exact finite-port Markov recursion that enables the numerical characterization of outage performance saturation as $N$ \rev{grows. The exact result is also used to measure the errors of existing approximations}.
\end{abstract}

\begin{IEEEkeywords}
Complex Wishart matrix, fluid antenna system (FAS), fluid antenna multiple access (FAMA), outage probability, spatial correlation, Jakes' model.
\end{IEEEkeywords}

\vspace{-2mm}
\section{Introduction}
\IEEEPARstart{F}{luid antenna} system (FAS) represents a hardware-agnostic umbrella system concept that treats the antenna as a reconfigurable physical-layer resource to broaden system design, considering both position and shape reconfigurabilities as native features for wireless communication systems design \cite{new2025tut,Lu-2025,hong2025contemporary,new2025flar,wu2024flu}. In its basic form, FAS on a single radio-frequency (RF) chain replaces a bank of simultaneously active antennas by a reconfigurable element that can occupy one of many candidate positions inside a given physical aperture. The fine spatial sampling can obtain great diversity benefits.

Since the seminal work by Wong {\em et al.}~in \cite{WongFAS2021,wong2020perfrom}, extensive research has been conducted to understand the diversity order of FAS under rich scattering scenarios, e.g., \cite{new2024fluida,espin2024new,G10_new2024MIMO-FAS}.

Besides utilizing FAS as a new, additional degree of freedom (DoF) for system performance enhancement, FAS provides a whole new way to multiple access, an entirely receiver-side scheme without the need for interference avoidance \cite{hong-fama26}. This is referred to as fluid antenna multiple access (FAMA). The rationale behind FAMA is to exploit signal fluctuation in the spatial domain across users and activate the desirable port(s) for combining and decoding. The fast FAMA scheme in \cite{WongFAMA2022} was the first of such techniques and it aims to use the spatial port in which the instantaneous signal quality is the best for decoding. However, identifying the best port in a symbol-by-symbol basis is extremely difficult. Subsequent effort hence opts for the more practical slow FAMA approach \cite{WongSlowFAMA2023}, which needs only to determine the port with the maximum signal-to-interference plus noise ratio (SINR). This scheme has recently been shown to be effective under 5G New Radio (NR) settings \cite{hong2025Downlink}. Several variants have later been developed to improve multiple-access performance by using signal combining \cite{Wong2024cuma,coma2024slow} and advanced coding including diffusion denoising \cite{hong2025coded,waqar2025turbocharging}. Moreover, deep learning techniques have been employed to make slow FAMA more practical \cite{Waqar2023,Eskandari2024}. Experiments for slow FAMA systems are reported in \cite{Liu-2025arxiv,zhang2024pixel,Liu-pixel26}.

Interestingly, the port-selection principle underlying FAMA is closely related to classical signal-to-interference ratio (SIR)-based selection combining (SC) in interference-limited diversity systems. In particular, Song \emph{et al.} \cite{Song2005} analyzed SC in Rayleigh fading with an arbitrary number of co-channel interferers, but assumed independent fading across the diversity branches. Stefanovi\'c \emph{et al.} \cite{Stefanovic2012} likewise derived closed-form output-SIR and outage expressions for multibranch SC with multiple independent Rayleigh interferers under independent diversity branches. Correlated SIR-based SC with multiple co-channel interferers was later considered by Petrovi\'c \emph{et al.} \cite{Petrovic2013}, but using a constant-correlation model for the desired and interfering signals. \rev{For two correlated Nakagami-$m$ branches, an infinite series was given by Karagiannidis \cite{Karag2003SIR}.} These classical results established the close connection between FAMA port selection and interference-aware selection diversity, while also highlighting the remaining analytical difficulty specific to FAS, i.e., retaining an arbitrary spatial covariance matrix, such as the full non-equicorrelated Jakes' covariance induced by a densely sampled aperture.

\rev{Existing FAMA analyses avoid this difficulty by simplifying the correlation. Common-factor models express every port through one common variable, either a reference port \cite{WongFAS2021} or a virtual reference that gives the same correlation to all pairs of ports \cite{WongFAMA2022,WongSlowFAMA2023,WongEL2022}. The block-correlation model divides the ports into independent groups with constant correlation inside each group \cite{espin2024new}. For two users, the correlation matrix can be reduced to its largest eigenvalues \cite{Xu2024}. Dependence has also been described by vine copulas \cite{Bataineh1}. These models are convenient for analysis, but in the absence of an exact reference the size of their errors is not known. This paper fills this gap: it retains all entries of a prescribed covariance matrix, such as that of Jakes, together with the explicit sum of the $U-1$ interference powers of slow FAMA \cite{WongSlowFAMA2023}, where $U$ is the number of users.}

Our key observation is that the FAMA\footnote{In this paper, we consider the slow FAMA strategy \cite{WongSlowFAMA2023} for its practicality.} outage event can be expressed through the diagonals of two independent complex Wishart matrices. In \cite{Morales2011}, Morales-Jim\'enez \emph{et al.}~derived exact rapidly convergent Laguerre-series representations for the joint cumulative distribution function (CDF) and probability density function (PDF) of the diagonal elements of an arbitrarily correlated complex Wishart matrix. Remarkably, their result is applicable here because slow FAMA depends on port coordinates, not on Wishart eigenvalues. Applying that machinery separately to the desired power and aggregate interference, and then integrating term-by-term, causes the original $N$-dimensional integral to factor into $N$ scalar integrals\rev{, where $N$ is the number of ports. We thus inherit from \cite{Morales2011} the expansion of the diagonal of \emph{one} Wishart matrix. What is new is the comparison of \emph{two} of them, and everything that follows from it}.

The main contributions are as follows. 
\begin{itemize}
\item Firstly, an exact series representation is derived for the interference-limited outage probability of an $N$-port FAS with $U-1$ explicitly modeled independent co-channel interferers under an arbitrary positive-definite spatial covariance matrix. The result retains the complete pairwise covariance structure while preserving the multi-interferer power model of the slow FAMA system. 
\item Second, the remaining scalar coupling integral is evaluated in closed form as a finite sum and, equivalently, as a terminating Appell $F_2$ function. \rev{The sum over the interference terms is also obtained in closed form, so that only one sum is truncated, with a guaranteed error bound.}
\item Third, for $U=2$ case, we obtain beta-prime per-port SIR statistics and an elementary exact two-port expression. 
\item Finally, the numerical results validate the limiting cases and quantify the effects of aperture, port density, and user count under the full Jakes' covariance model\rev{, and measure the errors of the models of \cite{WongSlowFAMA2023,espin2024new,Xu2024}}.
\end{itemize}

\vspace{-2mm}
\section{System Model}\label{sec:sysmodel}
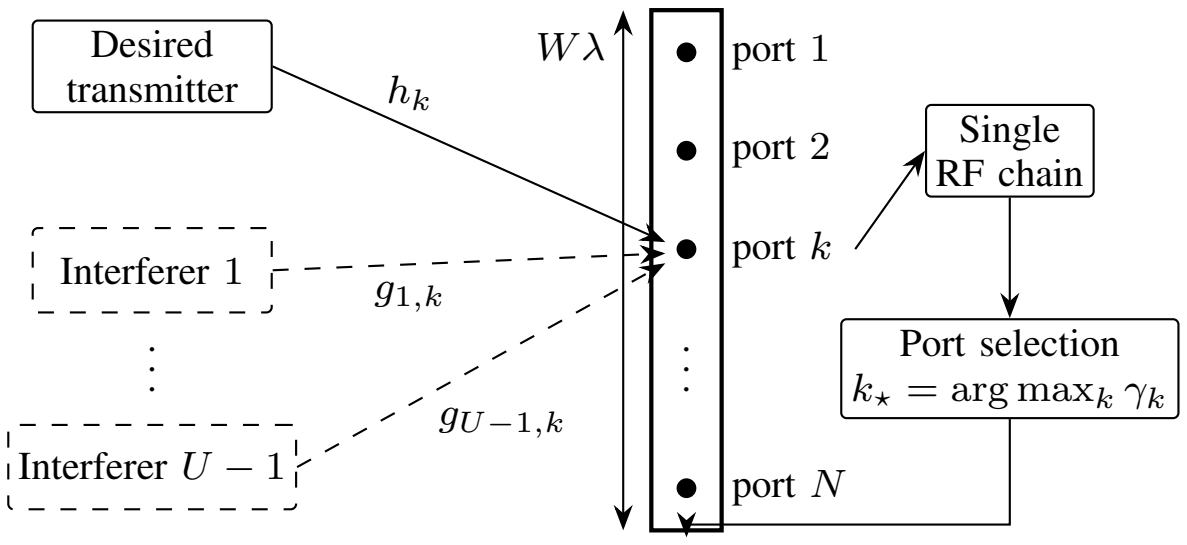
\begin{figure}[!t]
\centering
\begin{tikzpicture}[font=\footnotesize,>=Stealth,scale=.93,every node/.style={transform shape}]
\tikzset{bx/.style={draw,rounded corners=1pt,align=center,minimum height=6mm,inner sep=2pt}}
\node[bx,minimum width=17mm] (d) at (0,1.55) {Desired\\transmitter};
\node[bx,minimum width=17mm,dashed] (i1) at (0,0.1) {Interferer $1$};
\node at (0,-.5) {$\vdots$};
\node[bx,minimum width=17mm,dashed] (iL) at (0,-1.3) {Interferer $U-1$};
\draw[thick] (3.55,-1.75) rectangle (4.05,1.95);
\foreach \y/\n in {1.65/p1,0.95/p2,0.25/p3,-1.45/pN} \fill[black] (3.8,\y) circle (2pt) coordinate (\n);
\node at (3.8,-.5) {$\vdots$};
\node[right] at (4.0,1.65) {port $1$};\node[right] at (4.0,0.95) {port $2$};\node[right] at (4.0,.25) {port $k$};\node[right] at (4.0,-1.45) {port $N$};
\draw[->] (d.east) -- (3.65,.3) node[pos=.35,above] {$h_k$};
\draw[->,dashed] (i1.east) -- (3.65,.22) node[pos=.35,below] {$g_{1,k}$};
\draw[->,dashed] (iL.east) -- (3.65,.15) node[pos=.35,below right=-1pt] {$g_{U-1,k}$};
\draw[<->] (3.35,-1.75) -- (3.35,1.95) node[pos=.93,left] {$W\lambda$};
\node[bx] (rf) at (6.1,.95) {Single\\RF chain};
\node[bx] (sel) at (6.1,-.6) {Port selection\\$k_\star=\arg\max_k\gamma_k$};
\draw[->] (5.0,.25) -- (rf.west);\draw[->] (rf) -- (sel);
\draw[->] (sel.south) -- ++(0,-.75) -| (3.8,-1.8);
\end{tikzpicture}
\caption{\rev{Slow FAMA: a typical user receives the desired signal and $U-1$ co-channel interferers with an $N$-port fluid antenna of length $W\lambda$. The single RF chain is switched to the port with the largest signal-to-interference ratio $\gamma_k$.}}
\label{fig:system}
\end{figure}

Consider a $U$-user channel over the same channel use and a typical user equipped with an $N$-port FAS on one RF chain\rev{, as shown in Fig.~\ref{fig:system}}. The FAS is assumed to have a linear spatial aperture of length $W\lambda$\rev{, where $\lambda$ is the wavelength and $W$ is the aperture length in wavelengths}. The received signal at port $k$ of the typical user is expressed as
\begin{equation}
y_k
=
h_k s_0
+
\sum_{u=1}^{U-1}g_{u,k}s_u
+
\eta_k,
~k=1,\ldots,N,
\label{eq:received}
\end{equation}
where $h_k$ and $g_{u,k}$ denote the desired and interfering effective channels, respectively, \rev{$u$ is the index of the interferer,} and $\eta_k\sim\CN(0,\sigma_\eta^2)$ is the noise\rev{, with power $\sigma_\eta^2$}. Also, $s_0$ and $\{s_u\}$ are information symbols, with equal power $\sigma_s^2$ but they are of zero mean and independent.

For notational conciseness, define, for $u=1,\ldots,U-1$,
\begin{equation}\label{eq:channelvectors}
\left\{\begin{aligned}
\bm h&\sim\CN_N(\bm0,\Omega\bm R),\\
\bm g_u&\sim\CN_N(\bm0,\Omega\bm R),
\end{aligned}\right.
\end{equation}
where $\bm R$ is the spatial correlation matrix with $\diag(\bm R)=\bm1$, $\Omega$ is the average channel power, and all channel vectors are mutually independent. \rev{Here $\CN_N(\bm\mu,\bm\Sigma)$ is the circularly symmetric complex Gaussian distribution of dimension $N$ with mean $\bm\mu$ and covariance matrix $\bm\Sigma$, written as $\CN$ for $N=1$, $\bm0$ and $\bm1$ are vectors of zeros and ones, and $\diag(\cdot)$ is the vector of diagonal entries of a matrix.} Note that our subsequent analysis holds for any admissible positive-definite $\bm R$. For numerical results with practical relevance, we adopt the Jakes' model
\begin{equation}
[\bm R]_{k\ell}
=
J_0\!\left(
2\pi W\frac{k-\ell}{N-1}
\right),
\label{eq:jakes}
\end{equation}
where \rev{$[\cdot]_{k\ell}$ is the entry in row $k$ and column $\ell$ of a matrix, and} $J_0(\cdot)$ represents the Bessel function of the first kind and order zero. \rev{In \eqref{eq:channelvectors}, all links have the same covariance matrix. Section~\ref{sec:diffR} removes this assumption.}

\vspace{-2mm}
\subsection{Aggregate Interference Power}
At port $k$, the aggregate interfering signal is the term
\begin{equation}
v_k=\sum_{u=1}^{U-1}g_{u,k}s_u.
\label{eq:aggregatewaveform}
\end{equation}
Define the interference power by averaging over the independent transmitted symbols conditioned on the channels:
\begin{equation}
I_k
\triangleq
\frac{1}{\sigma_s^2}
\mathbb E_{\bm s}\!\left[
|v_k|^2\mid\{g_{u,k}\}
\right]
=
\sum_{u=1}^{U-1}|g_{u,k}|^2.
\label{eq:interferencepower}
\end{equation}
\rev{Here $\mathbb E_{\bm s}[\cdot]$ is the expectation over the symbols.} Hence, the SINR at port $k$ is given by
\begin{equation}
\gamma_k
=
\frac{|h_k|^2}
{\displaystyle\sum_{u=1}^{U-1}|g_{u,k}|^2+\nu},
~\mbox{where }
\nu\triangleq\frac{\sigma_\eta^2}{\sigma_s^2}.
\label{eq:SINR}
\end{equation}
Under Rayleigh fading, we have
\begin{equation}
I_k
\sim
\operatorname{Gamma}(U-1,\Omega).
\label{eq:IkGamma}
\end{equation}
\rev{Here $\operatorname{Gamma}(a,b)$ is the Gamma distribution with shape parameter $a$ and scale parameter $b$.} For the $U=2$ special case, this reduces to the exponential power of a single interfering channel.

\vspace{-2mm}
\subsection{Interference Estimation and Port Selection}
Port selection does not require separate estimation of each interfering channel. At each (user) receiver, candidate ports are sequentially probed within a channel-coherence interval. The ideal selection rule gives
\begin{equation}
k_\star
=
\arg\max_{1\leq k\leq N}\gamma_k.
\label{eq:selection}
\end{equation}
\rev{Here $k_\star$ is the selected port.} More treatments on how to perform port selection efficiently for slow FAMA can be found in \cite{hong2025Downlink,Waqar2023,Eskandari2024}.

\vspace{-2mm}
\subsection{Outage Probability and Wishart Representation}
Define the desired-signal power at port $k$ as
\begin{equation}
X_k\triangleq |h_k|^2.
\label{eq:Xk}
\end{equation}
An outage occurs when none of the candidate ports provides an SINR above a prescribed threshold $t$. Therefore,
\begin{align}
P_{\rm out}(t)
&=
\Prob\!\left(
\max_{1\leq k\leq N}\gamma_k\leq t
\right)
\nonumber\\
&=
\Prob\!\left(
X_k\leq t(I_k+\nu), k=1,\ldots,N
\right).
\label{eq:outdef}
\end{align}
\rev{Here $\Prob(\cdot)$ is the probability of an event.} In the interference-limited regime, or equivalently when $\nu\rightarrow0$, the per-port SINR reduces to the SIR
\begin{equation}
\gamma_k
=
\frac{X_k}{I_k}
=
\frac{|h_k|^2}
{\displaystyle\sum_{u=1}^{U-1}|g_{u,k}|^2}.
\label{eq:SIR}
\end{equation}
The outage probability then becomes
\begin{equation}
P_{\rm out}(t)
=
\Prob\!\left(
X_k<tI_k, k=1,\ldots,N
\right).
\label{eq:componentwiseoutage}
\end{equation}
Replacing ``$<$'' by ``$\leq$'' in
\eqref{eq:componentwiseoutage} does not change the probability because
the channel powers are continuously distributed.

For notational simplicity, let
\begin{equation}
L\triangleq U-1
\label{eq:Ldefinition}
\end{equation}
denote the number of interfering signals, and define the desired and interference power vectors as
\begin{equation}
\bm X
=
[X_1,\ldots,X_N]^T,
~\mbox{and }
\bm{\mathcal I}
=
[I_1,\ldots,I_N]^T.
\label{eq:powervectors}
\end{equation}
These vectors can be written as \rev{($(\cdot)^T$ is the transpose and $(\cdot)^H$ the conjugate transpose)}
\begin{equation}
\bm X
=
\diag(\bm h\bm h^H)
\label{eq:Xdiagonal}
\end{equation}
and
\begin{equation}
\bm{\mathcal I}
=
\diag\!\left(
\sum_{u=1}^{L}\bm g_u\bm g_u^H
\right).
\label{eq:Idiagonal}
\end{equation}

Consequently, the desired-signal and aggregate-interference power vectors are the diagonals of two independent central complex Wishart
matrices\rev{, denoted by $\CW_N(p,\bm\Sigma)$ for dimension $N$, $p$ DoF and covariance matrix $\bm\Sigma$}, i.e.,
\begin{align}
\bm h\bm h^H
&\sim
\CW_N(1,\Omega\bm R),
\label{eq:desiredWishart}\\
\sum_{u=1}^{L}\bm g_u\bm g_u^H
&\sim
\CW_N(L,\Omega\bm R).
\label{eq:interferenceWishart}
\end{align}
It is worth noting that the two Wishart matrices are independent because $\bm h$ is independent of $\bm g_1,\ldots,\bm g_L$.

When the number of DoF is smaller than $N$, the complete Wishart matrix is singular but this does not create a difficulty because the diagonal random vector is generated directly from the underlying Gaussian vectors and remains well defined.

Finally, because the desired and all the interfering links have the same average channel power $\Omega$, this common scale cancels from every per-port SIR:
\begin{equation}
\frac{\Omega X_k'}{\Omega I_k'}
=
\frac{X_k'}{I_k'}.
\end{equation}
\rev{Here $X_k'$ and $I_k'$ are the powers for $\Omega=1$.} Accordingly, performance analysis in the interference-limited regime can be performed using unit-scale channel vectors with covariance matrix $\bm R$, without loss of generality. The componentwise event in \eqref{eq:componentwiseoutage}, together with the Wishart-diagonal representations in \eqref{eq:Xdiagonal} and \eqref{eq:Idiagonal}, forms the starting point for the exact analysis developed in the following sections.

\vspace{-2mm}
\section{Wishart-Diagonal Expansion}
We summarize the representation in \cite{Morales2011} using a normalization convenient for the FAMA analysis. Let
\begin{equation}
\bm S=\bm H\bm H^{H}\sim\CW_N(p,\bm R),
\end{equation}
where $\bm H$ \rev{is an $N\times p$ complex matrix with} $p$ independent columns distributed as $\CN_N(\bm 0,\bm R)$. Hence, $\bm S$ is an $N\times N$ central complex Wishart matrix with $p$ DoF and covariance matrix $\bm R$. We also assume throughout that $\bm R$ is normalized such that $\diag(\bm R)=\bm 1$. Define the vector containing the diagonal entries of $\bm S$ as
\begin{equation}
\bm Y=\diag(\bm S)
     =[S_{11},\ldots,S_{NN}]^{T}.
\end{equation}
\rev{Here $S_{kk}$ is the $k$th diagonal entry of $\bm S$.} Its joint characteristic function is
\begin{equation}
\Phi_{\bm Y}(\bm\omega)
=
\det(\bm I_N-\mathrm j\bm R\bm\Lambda)^{-p},~\mbox{with }
\bm\Lambda=\Diag(\omega_1,\ldots,\omega_N),
\label{eq:cfwish}
\end{equation}
where $\bm I_N$ is an $N\times N$ identity matrix\rev{, $\det(\cdot)$ is the determinant, $\mathrm j$ is the imaginary unit and $\bm\omega=(\omega_1,\ldots,\omega_N)$ are the real arguments of the function}.

Now, introduce a diagonal scale matrix \rev{with positive entries $w_k$}
\begin{equation}
\bm W_s=\Diag(w_1,\ldots,w_N)
\end{equation}
\rev{(where $\Diag(\cdot)$ is the diagonal matrix with the given entries)} satisfying the convergence condition
\begin{equation}
\left\|
\bm I_N-\bm W_s\bm R\bm W_s
\right\|_2<1\rev{,}
\label{eq:conv}
\end{equation}
\rev{where $\|\cdot\|_2$ is the spectral norm, which for a Hermitian matrix, as here, is the largest absolute value of its eigenvalues.}
Also, define the auxiliary matrix
\begin{equation}
\bm B=\bm I_N-\bm W_s\bm R\bm W_s.
\label{eq:Bmatrix}
\end{equation}

\rev{Any $\bm W_s$ satisfying \eqref{eq:conv} gives the same result, and only the speed of convergence changes. We therefore use the same scale at all ports, $w_1=\cdots=w_N=w$, i.e., $\bm W_s=w\bm I_N$, where $w>0$ is a number to be chosen. The eigenvalues of $\bm B$ then lie between $1-w^2\lambda_{\max}$ and $1-w^2\lambda_{\min}$, where $\lambda_{\min}$ and $\lambda_{\max}$ are the smallest and largest eigenvalues of $\bm R$. The norm in \eqref{eq:conv} is as small as possible when these two ends have the same magnitude and opposite signs, which gives
\begin{equation}
w^2=\frac{2}{\lambda_{\min}+\lambda_{\max}} ~\Rightarrow~ \rho_B\triangleq\|\bm B\|_2=\frac{\lambda_{\max}-\lambda_{\min}}{\lambda_{\max}+\lambda_{\min}}.
\label{eq:wopt}
\end{equation}
This choice satisfies \eqref{eq:conv} for every positive-definite $\bm R$ and is used in all numerical results.}

From \cite{Morales2011}, the joint CDF of the vector $\bm Y=\diag(\bm S)$ admits an exact separable Laguerre-series representation
\begin{equation}
F_{\bm Y}(\bm y)
=
\sum_{\bm n\in\mathbb N_0^N}
c_p(\bm n;\bm R,\bm W_s)
\prod_{k=1}^{N}
\Delta_{n_k}^{p}(w_k^2y_k),
\label{eq:wishcdf}
\end{equation}
where
\[
\bm n=(n_1,\ldots,n_N),
~\mbox{with }
|\bm n|\triangleq n_1+\cdots+n_N,
\]
\rev{$\bm y=(y_1,\ldots,y_N)$ is the argument of the CDF, $n_k$ is the summation index of port $k$, $\mathbb N_0$ is the set of nonnegative integers, the numbers $c_p(\bm n;\bm R,\bm W_s)$ are the coefficients of the series, obtained below,} and
\begin{equation}
\Delta_n^p(x)
=
\begin{cases}
G_p(x), & n=0,\\[1mm]
\displaystyle
\frac{(n-1)!}{(p+n-1)!}
e^{-x}x^p\mathcal L_{n-1}^{p}(x),
& n\geq1.
\end{cases}
\label{eq:Delta}
\end{equation}
Here, $G_p(x)$ denotes the CDF of a unit-scale Gamma random variable with shape parameter $p$,
\begin{equation}
G_p(x)
=
\frac{1}{\Gamma(p)}
\int_0^x e^{-z}z^{p-1}\,dz,
\label{eq:gammaCDF}
\end{equation}
\rev{$\Gamma(\cdot)$ is the gamma function, $z$ is an integration variable,} and $\mathcal L_n^{p}(x)$ denotes the generalized Laguerre polynomial\rev{, of degree $n$ and parameter $p$, not to be confused with the number of interferers $L$}. Note that the dependence among the components of $\bm Y$ is entirely contained in the coefficients $c_p(\bm n;\bm R,\bm W_s)$. We next describe explicitly how these coefficients are obtained.

Introduce the auxiliary variables
\begin{equation}
\bm\tau=(\tau_1,\ldots,\tau_N).
\end{equation}
The variables $\tau_1,\tau_2,\ldots,\tau_N$ have no physical or probabilistic meaning. They are formal indeterminates used only to organize and extract the coefficients of the multivariate series. To make the construction explicit, define
\begin{equation}
\bm T\triangleq\Diag(\tau_1,\ldots,\tau_N).
\label{eq:Uaux}
\end{equation}
The complete coefficient family is generated by the formal power series
\begin{equation}
\mathcal C_p(\bm\tau)
\triangleq
\det(\bm I_N-\bm B\bm T)^{-p}
=
\sum_{\bm n\in\mathbb N_0^N}
c_p(\bm n;\bm R,\bm W_s)
\prod_{k=1}^{N}\tau_k^{n_k}.
\label{eq:masterGeneratingFunction}
\end{equation}
As a consequence, the coefficient $c_p(\bm n;\bm R,\bm W_s)$ is ultimately the coefficient of $\tau_1^{n_1}\cdots \tau_N^{n_N}$ in $\det(\bm I_N-\bm B\bm T)^{-p}$. The following construction separates this infinite multivariate series according to total polynomial order.

For each $j=1,\ldots,N$, define the polynomial
\begin{equation}
D_j(\bm\tau)
=
(-1)^j
\sum_{\substack{
\mathcal S\subseteq\{1,\ldots,N\}\\
|\mathcal S|=j
}}
\det(\bm B_{\mathcal S})
\prod_{i\in\mathcal S}\tau_i.
\label{eq:Dj}
\end{equation}
For a subset $\mathcal S=\{i_1,\ldots,i_j\}$, $\bm B_{\mathcal S}$ is the $j\times j$ principal submatrix obtained by retaining from $\bm B$ the rows and columns whose indices belong to $\mathcal S$\rev{, $B_{i,l}$ or $B_{il}$ is an entry of $\bm B$, and $|\mathcal S|$ is the number of elements of $\mathcal S$}:
\begin{equation}
\bm B_{\mathcal S}
=
[B_{i,l}]_{i,l\in\mathcal S}.
\label{eq:principalSubmatrix}
\end{equation}
Thus, $D_j(\bm\tau)$ is a homogeneous polynomial of total degree $j$. The principal-minor expansion of the determinant gives
\begin{equation}
\det(\bm I_N-\bm B\bm T)
=
1+\sum_{j=1}^{N}D_j(\bm\tau).
\label{eq:determinantExpansion}
\end{equation}

For example, $D_1(\bm\tau)=-\sum_{i=1}^{N}B_{ii}\tau_i$, whereas
\begin{equation}
D_2(\bm\tau)
=
\sum_{1\leq i<l\leq N}
\det
\begin{pmatrix}
B_{ii} & B_{il}\\
B_{li} & B_{ll}
\end{pmatrix}
\tau_i\tau_l.
\label{eq:D2example}
\end{equation}
Substituting \eqref{eq:determinantExpansion} into \eqref{eq:masterGeneratingFunction} and applying the generalized binomial expansion shows that the homogeneous component of total degree $q$\rev{, denoted by $\theta_q(\bm\tau)$,} can be expressed as
\begin{multline}
\theta_q(\bm\tau)
=
\sum_{\substack{
\ell_1,\ldots,\ell_N\geq0\\
\ell_1+2\ell_2+\cdots+N\ell_N=q
}}
\frac{
\Gamma\!\left(
p+\ell_1+\cdots+\ell_N
\right)
}{
\Gamma(p) 
} \times \\
\prod_{j=1}^{N}
\frac{[-D_j(\bm\tau)]^{\ell_j}}{\ell_j!}.
\label{eq:theta}
\end{multline}
\rev{Here the integer $\ell_j$ is the power to which $D_j(\bm\tau)$ is raised.} The constraint $\ell_1+2\ell_2+\cdots+N\ell_N=q$ ensures that every term in $\theta_q(\bm\tau)$ has total degree $q$, as $D_j(\bm\tau)$ has degree $j$.

After expanding \eqref{eq:theta} as a polynomial in $\tau_1,\ldots,\tau_N$, it can be uniquely written as
\begin{equation}
\theta_q(\bm\tau)
=
\sum_{\substack{
\bm n\in\mathbb N_0^N\\
|\bm n|=q
}}
c_p(\bm n;\bm R,\bm W_s)
\prod_{k=1}^{N}\tau_k^{n_k}.
\label{eq:theta_def}
\end{equation}
Therefore, for a given multi-index $\bm n=(n_1,\ldots,n_N)$, the coefficient used in the CDF series is the coefficient multiplying the monomial
$\tau_1^{n_1}\cdots \tau_N^{n_N}$ in $\theta_{|\bm n|}(\bm\tau)$:
\begin{equation}
c_p(\bm n;\bm R,\bm W_s)
=
\left[
\tau_1^{n_1}\cdots \tau_N^{n_N}
\right]
\theta_{|\bm n|}(\bm\tau).
\label{eq:cpcoeff}
\end{equation}
The notation
$[\tau_1^{n_1}\cdots \tau_N^{n_N}]$ denotes coefficient extraction.

For clarity, the coefficients of total order $q$ are obtained through the following procedure:
\begin{enumerate}
\item Construct $\bm B$ using (\ref{eq:Bmatrix}).
\item Compute the principal-minor polynomials $D_1(\bm\tau),\ldots,D_N(\bm\tau)$ from \eqref{eq:Dj}.
\item List all nonnegative integer tuples $(\ell_1,\ldots,\ell_N)$ satisfying $\ell_1+2\ell_2+\cdots+N\ell_N=q$.
\item Substitute these tuples into \eqref{eq:theta} and expand $\theta_q(\bm\tau)$.
\item Read the coefficient of each monomial $\tau_1^{n_1}\cdots \tau_N^{n_N}$ with $|\bm n|=q$. This coefficient is $c_p(\bm n;\bm R,\bm W_s)$.
\end{enumerate}

For example, at total order zero, the only admissible tuple is $\ell_1=\cdots=\ell_N=0$, and hence,
\begin{equation}
\theta_0(\bm\tau)=1,~\mbox{and }
c_p(\bm 0;\bm R,\bm W_s)=1.
\label{eq:theta0}
\end{equation}
At total order one, the only admissible choice is $\ell_1=1$ and $\ell_j=0$ for $j\geq2$. Therefore,
\begin{equation}
\theta_1(\bm\tau)=\frac{\Gamma(p+1)}{\Gamma(p)}
[-D_1(\bm\tau)]=
p\sum_{k=1}^{N}B_{kk}\tau_k,
\label{eq:theta1}
\end{equation}
so that
\begin{equation}
c_p(\bm e_k;\bm R,\bm W_s)
=
pB_{kk},
\label{eq:firstordercoeff}
\end{equation}
where $\bm e_k$ is the $k$th canonical vector. Higher-order coefficients are obtained in exactly the same way.

We now derive the PDF corresponding to \eqref{eq:wishcdf}. Since $\bm Y$ is continuously distributed, its joint PDF is obtained by differentiating the joint CDF once with respect to every component:
\begin{equation}
f_{\bm Y}(\bm y)=
\frac{\partial^N}
{\partial y_1\cdots\partial y_N}
F_{\bm Y}(\bm y).
\label{eq:pdfFromCDF}
\end{equation}
Under the convergence condition in \eqref{eq:conv}, the series in \eqref{eq:wishcdf} may be differentiated term by term. Because each factor $\Delta_{n_k}^p(w_k^2y_k)$ depends only on $y_k$, we have
\begin{align}
f_{\bm Y}(\bm y)
&=
\sum_{\bm n\in\mathbb N_0^N}
c_p(\bm n;\bm R,\bm W_s)
\prod_{k=1}^{N}
\frac{\partial}{\partial y_k}
\Delta_{n_k}^p(w_k^2y_k)
\nonumber\\
&=
\sum_{\bm n\in\mathbb N_0^N}
c_p(\bm n;\bm R,\bm W_s)
\prod_{k=1}^{N}
w_k^2
\left.
\frac{d}{dx}\Delta_{n_k}^p(x)
\right|_{x=w_k^2y_k},
\label{eq:cdfDifferentiation}
\end{align}
where the factor $w_k^2$ follows from the chain rule.

Define
\begin{equation}
\varphi_{p+n}^{(n)}(x)
\triangleq
\frac{d}{dx}\Delta_n^p(x).
\label{eq:gDefinition}
\end{equation}
For $n=0$, differentiating the Gamma CDF gives
\begin{equation}
\frac{d}{dx}\Delta_0^p(x)
=
\frac{d}{dx}G_p(x)
=
\frac{1}{\Gamma(p)}
e^{-x}x^{p-1}.
\label{eq:DeltaDerivativeZero}
\end{equation}
Because $\Gamma(p)=(p-1)!$ for integer $p$, we then get
\begin{equation}
\frac{d}{dx}\Delta_0^p(x)
=
\frac{0!}{(p-1)!}
e^{-x}x^{p-1}\mathcal L_0^{p-1}(x).
\end{equation}
On the other hand, for $n\geq1$, differentiation of \eqref{eq:Delta}, together with the Laguerre identity
\begin{equation}
\frac{d}{dx}
\left[
e^{-x}x^p\mathcal L_{n-1}^{p}(x)
\right]
=
n e^{-x}x^{p-1}\mathcal L_n^{p-1}(x),
\label{eq:LaguerreDerivative}
\end{equation}
gives
\begin{align}
\frac{d}{dx}\Delta_n^p(x)
&=
\frac{(n-1)!}{(p+n-1)!}
n e^{-x}x^{p-1}\mathcal L_n^{p-1}(x)
\nonumber\\
&=
\frac{n!}{(p+n-1)!}
e^{-x}x^{p-1}\mathcal L_n^{p-1}(x).
\label{eq:DeltaDerivative}
\end{align}
Consequently, for every $n\geq0$, we have
\begin{equation}
\varphi_{p+n}^{(n)}(x)
=
\frac{n!}{(p+n-1)!}
e^{-x}x^{p-1}\mathcal L_n^{p-1}(x).
\label{eq:gder}
\end{equation}
Substituting \eqref{eq:gder} into \eqref{eq:cdfDifferentiation} yields the joint PDF
\begin{equation}
f_{\bm Y}(\bm y)
=
\sum_{\bm n\in\mathbb N_0^N}
c_p(\bm n;\bm R,\bm W_s)
\prod_{k=1}^{N}
w_k^2
\varphi_{p+n_k}^{(n_k)}(w_k^2y_k).
\label{eq:wishpdf}
\end{equation}

As such, the same coefficients $c_p(\bm n;\bm R,\bm W_s)$ appear in both the CDF and the PDF. The passage from \eqref{eq:wishcdf} to \eqref{eq:wishpdf} only differentiates the one-dimensional basis functions:
\begin{equation}
\Delta_n^p(x)
\longmapsto
\frac{d}{dx}\Delta_n^p(x)
=
\varphi_{p+n}^{(n)}(x).
\end{equation}
Equations \eqref{eq:wishcdf} and \eqref{eq:wishpdf} thus provide the separable CDF and PDF representations in the outage analysis below.

\begin{revised}
\subsection{Validity for Rank-One Wishart Matrices}\label{sec:rankone}
The desired signal has $p=1$, so that its Wishart matrix is singular for $N\geq2$. The expansion remains valid because it describes only the diagonal, which has an ordinary density: the channels at the $N$ ports are jointly Gaussian with the invertible covariance matrix $\bm R$. To prove it, we compare Laplace transforms. For any $p\geq1$ and $\omega_1,\ldots,\omega_N\ge0$,
\begin{equation}
\mathbb E\big[e^{-\sum_k\omega_kw_k^2Y_k}\big]=\det(\bm I_N+\bm W_s\bm R\bm W_s\bm\Lambda)^{-p}.
\label{eq:lap}
\end{equation}
On the other side, the Laplace transform of \eqref{eq:gder} is
\begin{equation}
\int_0^\infty e^{-\omega x}\varphi_{p+n}^{(n)}(x)\,dx=\frac{1}{(1+\omega)^{p}}\left(\frac{\omega}{1+\omega}\right)^{n}.
\label{eq:lapphi}
\end{equation}
Inserting \eqref{eq:lapphi} into \eqref{eq:wishpdf} and summing with \eqref{eq:masterGeneratingFunction} at $\tau_k=\omega_k/(1+\omega_k)$ gives exactly \eqref{eq:lap}. The Wishart matrix is never inverted, and nothing requires $p\geq N$.

\subsection{Absolute Convergence}\label{sec:abs}
Condition \eqref{eq:conv} also guarantees that
\begin{equation}
\sum_{\bm n}|c_p(\bm n;\bm R,\bm W_s)|<\infty,~\mbox{for every } p\geq1.
\label{eq:abssum}
\end{equation}
If $|\tau_k|<1/\|\bm B\|_2$ for all $k$, all eigenvalues of $\bm B\bm T$ have magnitude below one and \eqref{eq:masterGeneratingFunction} cannot blow up, so that its power series converges. Since $\|\bm B\|_2<1$, the point $\tau_1=\cdots=\tau_N=1$ is strictly inside this region, where a power series converges absolutely.
\end{revised}

\vspace{-2mm}
\section{General Outage Result}\label{sec:general_outage}
\rev{We first derive the outage probability for any number of ports and users when all links have the same covariance matrix $\bm R$, which may be any positive-definite matrix. We then show how to calculate it, check it against simple cases, and, at the end of the section, study low thresholds and extend the result to interferers with different covariance matrices.}

\rev{We call ideal-port the outage probability when the best port is always found, and write it as $P_{\rm out}^{(N,U)}(t)$ to show the number of ports and users.} From Section~\ref{sec:sysmodel},
\begin{equation}
P_{\rm out}^{(N,U)}(t)
=
\Prob\!\left(
X_k\leq tI_k, 
k=1,\ldots,N
\right).
\label{eq:component}
\end{equation}

Since $\bm X$ and $\bm{\mathcal I}$ are independent, \eqref{eq:component} can be
written as
\begin{equation}
P_{\rm out}^{(N,U)}(t)
=
\int_{\mathbb R_+^N}
F_{\bm X}(t\bm i)
f_{\bm{\mathcal I}}(\bm i)
\,d\bm i.
\label{eq:Nint}
\end{equation}

\rev{Here $F_{\bm X}$ is the joint CDF of $\bm X$, $f_{\bm{\mathcal I}}$ is the joint PDF of $\bm{\mathcal I}$, $\bm i=(i_1,\ldots,i_N)$ is the vector of integration variables, and $\mathbb R_+^N$ is the set where all of them are nonnegative.}

Although \eqref{eq:Nint} is exact, direct numerical evaluation requires an $N$-dimensional integration. The separable Wishart-diagonal representations developed in the previous section instead convert \eqref{eq:Nint} into a double multi-index series whose scalar coupling kernel admits a finite closed-form representation.

\begin{theorem}\label{th:main}
For spatially correlated Rayleigh fading with common normalized covariance matrix $\bm R$, $N$ FAS ports, and $U\geq2$ users, let $L=U-1$. In the interference-limited regime, the ideal-port outage probability is given by
\begin{multline}
P_{\rm out}^{(N,U)}(t)
=
\sum_{\bm n\in\mathbb N_0^N}
\sum_{\bm m\in\mathbb N_0^N}
c_1(\bm n;\bm R,\bm W_s)
c_L(\bm m;\bm R,\bm W_s)
\\
\times
\prod_{k=1}^{N}
\mathcal J_{n_k,m_k}^{(L)}(t),
\label{eq:main}
\end{multline}
where the coefficient families $c_1$ and $c_L$ are generated by \eqref{eq:Dj}--\eqref{eq:cpcoeff}, with $p=1$ and $p=L$, respectively\rev{, and $\bm n$ and $\bm m=(m_1,\ldots,m_N)$ are the indices of the desired signal and of the interference}.\footnote{Since the desired-signal and interference vectors have the same covariance matrix $\bm R$, the same admissible scale matrix $\bm W_s$ satisfying \eqref{eq:conv} can be used in both expansions.} The scalar coupling kernel \rev{$\mathcal J_{n,m}^{(L)}(t)$} admits the finite representation
\begin{multline}
\mathcal J_{n,m}^{(L)}(t)=\delta_{n0}\delta_{m0}- \\
t^m\sum_{i=0}^{\min(L,n)}
(-1)^i
\binom{L}{i}
\frac{(L+m)_{n-i}}
{(n-i)!(1+t)^{L+m+n-i}},
\label{eq:Jfinitecompact}
\end{multline}
where $(a)_i$\rev{${}=a(a+1)\cdots(a+i-1)$} represents the Pochhammer symbol\rev{, with $(a)_0=1$,} and $\delta_{ij}$ is the Kronecker delta.
\end{theorem}

\begin{proof}
Insert \eqref{eq:wishcdf} with $p=1$ for $F_{\bm X}$ and \eqref{eq:wishpdf} with $p=L$ for $f_{\bm{\mathcal I}}$ into \eqref{eq:Nint}. \rev{Summation and integration may be interchanged if the integrals of the absolute values of all terms have a finite sum. To verify it, we use a classical bound on the generalized Laguerre polynomial of degree $m$ and parameter $a\geq0$,
\begin{equation}
e^{-x/2}\left|\mathcal L_m^{a}(x)\right|\leq\binom{m+a}{m},~~x\geq0.
\label{eq:lagbound}
\end{equation}
For the desired signal ($p=1$), \eqref{eq:Delta} can be written as $\Delta_n^1(x)=e^{-x}[\mathcal L_{n-1}^0(x)-\mathcal L_n^0(x)]$ for $n\geq1$, and \eqref{eq:lagbound} with $a=0$ gives $|\Delta_n^1(x)|\leq2$. For the interference ($p=L$), the polynomial in \eqref{eq:gder} has degree $m$ and parameter $a=L-1$, and \eqref{eq:lagbound} gives $\int_0^\infty|\varphi_{L+m}^{(m)}(x)|\,dx\leq2^L$. Each port thus contributes at most $2\cdot2^L$, and the sum over all terms is at most $2^{N(L+1)}\sum_{\bm n}|c_1(\bm n;\bm R,\bm W_s)|\sum_{\bm m}|c_L(\bm m;\bm R,\bm W_s)|$, which is finite by \eqref{eq:abssum}, including the rank-one case.} Since each term is separable across the $N$ coordinates, the $N$-dimensional integral factors into a product of scalar integrals. After the change of variable $z=w_k^2i_k$, all scale factors cancel and
\begin{equation}
\mathcal J_{n,m}^{(L)}(t)
=
\int_0^\infty
\Delta_n^1(tz)
\varphi_{L+m}^{(m)}(z)\,dz.
\label{eq:Jdef}
\end{equation}

For $n=0$, $\Delta_0^1(tz)=1-e^{-tz}$, and the Laplace transform of $\varphi_{L+m}^{(m)}$ immediately gives \eqref{eq:J0}.

For $n\geq1$,
\begin{equation}
\Delta_n^1(tz)
=
\frac{t}{n}e^{-tz}z\mathcal L_{n-1}^{1}(tz),
\end{equation}
which, together with \eqref{eq:gder}, gives
\begin{multline}
\mathcal J_{n,m}^{(L)}(t)
=
\frac{t}{n}\frac{m!}{(L+m-1)!}
\int_0^\infty
e^{-(1+t)z}z^L\\
\times
\mathcal L_{n-1}^{1}(tz)
\mathcal L_m^{L-1}(z)\,dz.
\label{eq:Jlag}
\end{multline}
Expanding the two Laguerre polynomials yields the terminating double sum
\begin{multline}
\mathcal J_{n,m}^{(L)}(t)
=\frac{t}{n}\frac{m!}{(L+m-1)!}
\sum_{i=0}^{n-1}\sum_{l=0}^{m}
(-1)^{i+l}
\binom{n}{i+1}\\
\times
\binom{m+L-1}{m-l}
\frac{t^i\Gamma(L+i+l+1)}
{i!\,l!(1+t)^{L+i+l+1}}.
\label{eq:Jfinite}
\end{multline}
Identification with the terminating definition of $F_2$ gives \eqref{eq:Jappell}. Alternatively, carrying out one of the finite sums by the Chu-Vandermonde identity and collecting equal powers of $(1+t)^{-1}$ yields \eqref{eq:Jfinitecompact}, which establishes the finite representation.
\end{proof}

Several useful consequences follow immediately from \eqref{eq:Jfinitecompact}. For $n=0$, it is known that
\begin{equation}
\mathcal J_{0,m}^{(L)}(t)=\delta_{m0}-\frac{t^m}{(1+t)^{L+m}},
\label{eq:J0}
\end{equation}
whereas for $n\geq1$ the kernel requires at most $L+1=U$ elementary terms, independently of $m$. Thus, evaluation of the scalar kernel does not require a general-purpose implementation of a multivariate hypergeometric function.

An equivalent representation, useful for connecting \eqref{eq:Jfinitecompact} with standard special functions, is
\begin{multline}
\mathcal J_{n,m}^{(L)}(t)=\frac{Lt}{(1+t)^{L+1}}\times\\
F_2\!\left(
L+1;1-n,-m;2,L;
\frac{t}{1+t},
\frac{1}{1+t}
\right),
~n\geq1,
\label{eq:Jappell}
\end{multline}
where
\begin{equation}
F_2(a;b_1,b_2;c_1,c_2;x,y)
=
\sum_{i=0}^{\infty}\sum_{l=0}^{\infty}
\frac{(a)_{i+l}(b_1)_i(b_2)_l}
{(c_1)_i(c_2)_l\,i!\,l!}
x^iy^l.
\label{eq:F2def}
\end{equation}
\rev{This is the Appell function of parameters $a,b_1,b_2,c_1,c_2$ and arguments $x,y$.} Since $1-n$ and $-m$ are nonpositive integers, the Appell series terminates. Equation \eqref{eq:Jfinitecompact}, however, is more convenient computationally because its number of terms is controlled by $L=U-1$, rather than by both $n$ and $m$.

\vspace{-2mm}
\subsection{Generating Function of the Scalar Coupling Kernel}
The structure of the coupling coefficients can be characterized compactly by a bivariate generating function\rev{, i.e., a power series in two auxiliary variables $x$ and $y$ whose coefficients are the values of the kernel}. Summing \eqref{eq:Jfinitecompact} over $n$ first gives
\begin{equation}
\sum_{n=0}^{\infty}
\mathcal J_{n,m}^{(L)}(t)x^n
=
\delta_{m0}
-
\frac{t^m(1-x)^L}
{(1+t-x)^{L+m}}.
\label{eq:Jgen_n}
\end{equation}
A subsequent summation over $m$ yields
\begin{align}
\mathcal H_L(x,y;t)
&\triangleq
\sum_{n=0}^{\infty}
\sum_{m=0}^{\infty}
\mathcal J_{n,m}^{(L)}(t)x^ny^m\notag\\
&=1-
\frac{(1-x)^L}
{(1+t-x)^{L-1}(1+t-x-ty)},
\label{eq:Jgen}
\end{align}
which provides an alternative characterization of the entire coupling kernel without explicit reference to Appell functions.

For $U=2$, i.e., $L=1$, \eqref{eq:Jgen} reduces to the particularly simple rational form
\begin{equation}
\mathcal H_1(x,y;t)
=
\frac{t(1-y)}
{1+t-x-ty}.
\label{eq:Jgen_U2}
\end{equation}
Therefore, the increase in the number of interferers does not increase the dimensionality of the scalar generating function; for general $U$ it enters through the integer power $L$ in \eqref{eq:Jgen}.

\vspace{-2mm}
\subsection{Total-Order Truncation and Computational Rearrangement}\label{sec:trunc}
For numerical evaluation, it is convenient to group the outer Wishart expansion according to the total multi-index order
\begin{equation}
|\bm n|=n_1+\cdots+n_N.
\end{equation}
Define
\begin{equation}
\mathcal G_{\bm n}^{(L)}(t)
\triangleq
\sum_{\bm m\in\mathbb N_0^N}
c_L(\bm m;\bm R,\bm W_s)
\prod_{k=1}^{N}
\mathcal J_{n_k,m_k}^{(L)}(t).
\label{eq:Gn}
\end{equation}
Then \eqref{eq:main} may be reorganized as
\begin{equation}
P_{\rm out}^{(N,U)}(t)
=
\sum_{q=0}^{\infty}S_q^{(N,U)}(t),
\label{eq:order_series}
\end{equation}
where
\begin{equation}
S_q^{(N,U)}(t)
=
\sum_{\substack{\bm n\in\mathbb N_0^N\\|\bm n|=q}}
c_1(\bm n;\bm R,\bm W_s)
\mathcal G_{\bm n}^{(L)}(t).
\label{eq:Sq}
\end{equation}
\rev{This is the sum of all terms of total order $q$.} Thus, a total-order-$K$ approximation is naturally defined as
\begin{equation}
P_{{\rm out},K}^{(N,U)}(t)
\triangleq
\sum_{q=0}^{K}S_q^{(N,U)}(t).
\label{eq:truncated}
\end{equation}

\rev{In \eqref{eq:truncated}, only the sum over $\bm n$ is truncated, whereas \eqref{eq:Gn} still has an infinite sum over $\bm m$. We now show that this sum can be calculated exactly, so that $K$ is the only numerical parameter.}

\begin{revised}
\begin{theorem}[Closed form of the inner sum]\label{th:single}
Let $\bm R_{\mathcal S}$ be the submatrix of $\bm R$ for the ports of a set $\mathcal S$, $\bm W_s=w\bm I_N$, and $\bm D_{\mathcal S}$ the diagonal matrix of the auxiliary variables $x_k$, $k\in\mathcal S$, and $\bm I_{\mathcal S}$ the identity matrix of the same size. Then
\begin{equation}
\mathcal G_{\bm n}^{(L)}(t)=\sum_{\mathcal S}(-1)^{|\mathcal S|}\psi_{\mathcal S}(\bm n),
\label{eq:Gclosed}
\end{equation}
where the sum is over the sets $\mathcal S\subseteq\{1,\ldots,N\}$ that contain all ports with $n_k\geq1$, and $\psi_{\mathcal S}(\bm n)$ is the coefficient of $\prod_{k\in\mathcal S}x_k^{n_k}$ in
\begin{equation}
\Psi_{\mathcal S}=\left[\frac{\prod_{k\in\mathcal S}(1-x_k)}{\det(\bm I_{\mathcal S}+t\,w^2\bm R_{\mathcal S}-\bm D_{\mathcal S})}\right]^{L},
\label{eq:Psi}
\end{equation}
with $\Psi_{\emptyset}=1$ for the empty set $\emptyset$.
\end{theorem}
\begin{proof}
By \eqref{eq:Jgen_n}, $\mathcal J_{n,m}^{(L)}(t)$ is $\delta_{n0}\delta_{m0}$ minus the coefficient of $x^n$ in $\big(\frac{1-x}{1+t-x}\big)^L\big(\frac{t}{1+t-x}\big)^m$. In the product over the ports in \eqref{eq:Gn}, choose at each port one of these two parts, and let $\mathcal S$ be the set of ports where the second one is chosen. Outside $\mathcal S$, only $n_k=m_k=0$ contributes. Inside $\mathcal S$, the sum over $\bm m$ is the series \eqref{eq:masterGeneratingFunction} with $p=L$ and $\tau_k=t/(1+t-x_k)$, i.e., a determinant. The result is
\begin{equation}
\left[\frac{\prod_{k\in\mathcal S}(1-x_k)}{\det\!\big((1+t)\bm I_{\mathcal S}-\bm D_{\mathcal S}-t\bm B_{\mathcal S}\big)}\right]^{L},
\end{equation}
which is \eqref{eq:Psi}, because $\bm B_{\mathcal S}=\bm I_{\mathcal S}-w^2\bm R_{\mathcal S}$.
\end{proof}

The meaning of the theorem is simple. The outage probability is one minus the probability that at least one port is good, and inclusion-exclusion writes it as $P_{\rm out}=\sum_{\mathcal S}(-1)^{|\mathcal S|}Q_{\mathcal S}$, where $Q_{\mathcal S}=\Prob(X_k>tI_k,\,k\in\mathcal S)$ is the probability that all ports of $\mathcal S$ are good. Combining \eqref{eq:Gclosed} with \eqref{eq:Sq} gives
\begin{equation}
Q_{\mathcal S}=\sum_{\bm n}c_1(\bm n;\bm R,\bm W_s)\,\psi_{\mathcal S}(\bm n),
\label{eq:QS}
\end{equation}
where $\bm n$ has nonzero entries only inside $\mathcal S$. The interference, with all its terms in $\bm m$, is now inside one determinant.

\emph{Coefficients.} Both $c_1$ and $\psi_{\mathcal S}$ are coefficients of powers of a determinant and follow from the same recursion. For example, with $c_p(\bm 0;\bm R,\bm W_s)=1$,
\begin{multline}
c_p(\bm n;\bm R,\bm W_s)=\sum_{\mathcal S\neq\emptyset}(-1)^{|\mathcal S|+1}\det(\bm B_{\mathcal S})\\
\times\frac{|\bm n|+(p-1)|\mathcal S|}{|\bm n|}\,c_p(\bm n-\bm 1_{\mathcal S};\bm R,\bm W_s),
\label{eq:rec}
\end{multline}
where the vector $\bm 1_{\mathcal S}$ has ones at the ports of $\mathcal S$ and zeros elsewhere, and only the sets with $n_k\geq1$ for all $k\in\mathcal S$ contribute. This gives the same coefficients as \eqref{eq:cpcoeff} without listing tuples.

\emph{Error control.} How large can the truncation error be? The next result bounds it with three numbers only: the number of ports, the order $K$ and $\rho_B$.
\begin{proposition}[Guaranteed error bound]\label{prop:err}
For every truncation order $K$,
\begin{multline}
\left|P_{\rm out}^{(N,U)}(t)-P_{{\rm out},K}^{(N,U)}(t)\right|\\
\leq\sum_{j=1}^{N}\binom{N}{j}\sum_{q=K+1}^{\infty}\binom{q+j-1}{j-1}\rho_B^{\,q}.
\label{eq:errbound}
\end{multline}
\end{proposition}
\begin{proof}
See Appendix~\ref{app:err}.
\end{proof}
The index $j$ is the size of the set $\mathcal S$, and $q$ is the total order of the neglected terms. The bound falls essentially as $\rho_B^K$, but it is a worst case that ignores the changes of sign of the terms. The actual convergence is much faster, as shown in Section~\ref{sec:conv}.

\emph{Cost and Toeplitz covariance.} A set with $j$ ports has $\binom{K+j}{j}$ terms, so that there are at most $\sum_{j=1}^N\binom Nj\binom{K+j}{j}$ terms. When $\bm R$ is Toeplitz, as in Jakes' model, $Q_{\mathcal S}$ depends only on the distances between the ports of $\mathcal S$. Translated or mirrored sets have the same $Q_{\mathcal S}$, which is calculated only once. This grouping is exact for $Q_{\mathcal S}$. It does not hold for the individual terms of \eqref{eq:Gn}--\eqref{eq:Sq}, because $\mathcal G_{\bm n}^{(L)}(t)$ involves all ports and changes when $\bm n$ is translated inside a finite array.
\end{revised}

\vspace{-2mm}
\subsection{Consistency Checks}
For $N=1$, the outage probability can be evaluated directly from the scalar exponential and gamma distributions, giving
\begin{equation}
P_{\rm out}^{(1,U)}(t)=1-(1+t)^{-(U-1)}.
\label{eq:single}
\end{equation}
This is the CDF of a beta-prime random variable with parameters $(1,U-1)$\rev{, i.e., of the ratio of two independent unit-scale gamma variables with these shape parameters}.

For the special case with independent ports, $\bm R=\bm I_N$, the port SIRs are independent and
\begin{equation}
P_{\rm out}^{(N,U)}(t)=\left[1-(1+t)^{-(U-1)}\right]^N.
\label{eq:ind}
\end{equation}
In the limiting case of fully correlated ports, $\bm R\rightarrow\bm1\bm1^H$, all ports see the same SIR and the outage probability approaches \eqref{eq:single}. This singular limiting covariance lies on the boundary of the positive-definite matrices assumed in the theorem.

\begin{revised}
\subsection{Low Thresholds and Diversity Order}
For any $N$ and $U$, the outage probability follows a simple law when $t$ is small. An outage then requires all $X_k$ to be close to zero, where their joint density is practically constant and equal to $1/\det(\bm R)$. Given the interference, the outage probability is the volume $\prod_ktI_k$ times this constant, and
\begin{equation}
P_{\rm out}^{(N,U)}(t)\approx \frac{t^N}{\det(\bm R)}\,\mathbb E\Big[\prod_{k=1}^NI_k\Big],~~t\to0.
\label{eq:highsir}
\end{equation}
Here $\mathbb E[\cdot]$ is the expectation. The average is $\sum_{\varpi}L^{\mathrm{cyc}(\varpi)}\prod_{k}[\bm R]_{k\varpi(k)}$, where the sum is over the $N!$ permutations $\varpi$ of the ports and $\mathrm{cyc}(\varpi)$ is the number of cycles of $\varpi$. For $N=U=2$ and correlation coefficient $\rho$ between the ports, \eqref{eq:highsir} becomes $t^2(1+|\rho|^2)/(1-|\rho|^2)$, in agreement with the exact formula \eqref{eq:2port} of the next section.

The diversity order is thus $N$ as long as $\bm R$ is invertible. Correlation sets the price: when the ports are packed closely, $\det(\bm R)\to0$, and the slope $N$ appears only at thresholds too low to be of interest. For Jakes' correlation and $N=6$, $\det(\bm R)=0.56$ for $W=2$, but $2.1\times10^{-6}$ for $W=1$. The same small eigenvalues bring $\rho_B$ close to one. Saturation with dense ports and slow convergence of the series have therefore the same cause: redundant ports.

\subsection{Interferers with Different Covariance Matrices}\label{sec:diffR}
So far, the desired signal and all interferers have the same covariance matrix $\bm R$. Suppose now that the desired channel has covariance matrix $\bm R_0$ and that interferer $u$ has covariance matrix $\bm R_u$, $u=1,\ldots,L$, with its average power on the diagonal. The diagonal of the interference matrix then has the Laplace transform $\prod_u\det(\bm I_N+w^2\bm R_u\bm\Lambda)^{-1}$ instead of \eqref{eq:lap}, and each step of the analysis is repeated with this product. The result is the same, with $\bm R_0$ in the coefficients $c_1$ and
\begin{equation}
\Psi_{\mathcal S}=\prod_{u=1}^{L}\frac{\prod_{k\in\mathcal S}(1-x_k)}{\det(\bm I_{\mathcal S}+t\,w^2\bm R_{u,\mathcal S}-\bm D_{\mathcal S})},
\label{eq:Psidiff}
\end{equation}
where $\bm R_{u,\mathcal S}$ is the submatrix of $\bm R_u$ for the ports of $\mathcal S$, and $w$ satisfies \eqref{eq:conv} for all the matrices. This covers interferers with different powers and directions of arrival.
\end{revised}

\section{Two-User FAMA}
When $U=2$, $L=U-1=1$ and
\begin{equation}
\gamma_k=\frac{|h_k|^2}{|g_k|^2}.
\end{equation}
\rev{Here $g_k=g_{1,k}$ is the channel of the single interferer.} At every individual port, we have
\begin{equation}
F_\gamma(t)=\frac{t}{1+t},~\mbox{and } f_\gamma(t)=\frac{1}{(1+t)^2}.
\label{eq:bp11}
\end{equation}
\rev{These are the CDF and the PDF of $\gamma_k$.} Thus, the difficulty is in the joint dependence across ports.

\subsection{Exact Two-Port Closed Form}
\begin{figure}[t]
\centering
\includegraphics[width=\columnwidth]{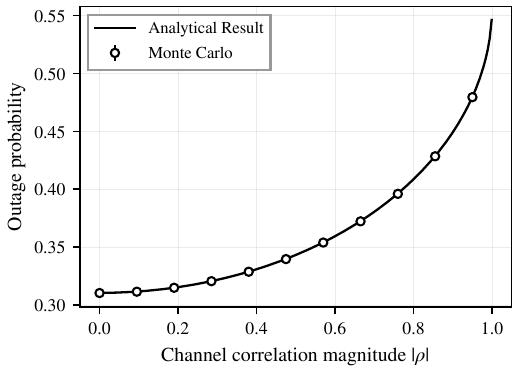}
\caption{Two-port, two-user outage probability versus channel correlation magnitude for $t=1$ dB. The line is the exact result in \eqref{eq:2port}; markers are Monte Carlo estimates, with error bars indicating 95\% confidence intervals.}\label{fig:2port}
\end{figure}

For two ports with complex channel correlation $\rho$ and $\kappa =|\rho|^2$, we define\rev{, to shorten the formulas,}
\begin{equation}
\vartheta \triangleq\frac{t}{1+t},~\mbox{and } \varepsilon\triangleq \vartheta (1-\vartheta ).
\end{equation}
Direct summation of the bivariate Wishart expansion gives\rev{, as detailed in Appendix~\ref{app:2port},}
\begin{equation}
P_{\rm out}^{(2,2)}(t,\kappa )
=\vartheta -\varepsilon\sqrt{\frac{1-\kappa }{1-\kappa +4\varepsilon \kappa }}.
\label{eq:2port}
\end{equation}
Equivalently,
\begin{equation}
P_{\rm out}^{(2,2)}
=\frac{t}{1+t}-\frac{t}{1+t}
\sqrt{\frac{1-\kappa }{(1+t)^2-\kappa (1-t)^2}}.
\label{eq:2portt}
\end{equation}
The limits are immediate:
\begin{equation}
\kappa =0:\;P_{\rm out}=\vartheta ^2,~\mbox{and } \kappa \rightarrow1:\;P_{\rm out}=\vartheta .
\end{equation}
Fig.~\ref{fig:2port} compares \eqref{eq:2port} with an independent Monte Carlo simulation. It also quantifies the diversity loss continuously between independent and coincident ports. \rev{Formula \eqref{eq:2port} is also the outage probability of dual SIR-based SC with one interferer in correlated Rayleigh fading, for which \cite{Karag2003SIR} gives an infinite series (for Nakagami-$m$ fading). We are not aware of a previous elementary form.}

\vspace{-2mm}
\section{Consistency Analysis}\label{sec:published_validation}
Table~\ref{tab:comparison} compares this work with recent FAMA analyses. Comparisons are restricted to matching channel models and outage definitions, since previous works adopt different spatial representations, approximations, or bounds. Unlike common-factor \cite{WongFAMA2022,WongSlowFAMA2023} and block-correlation \cite{espin2024new} models, the present formulation directly retains an arbitrary positive-definite covariance matrix $\bm R$ in the exact joint outage calculation.

\begin{table*}[t]
\centering
\caption{Comparison with Related Analytical FAMA Results}\label{tab:comparison}
\renewcommand{\arraystretch}{1.1}
\begin{tabular}{p{3.3cm}p{1cm}p{1cm}p{3.8cm}p{5.2cm}}
\toprule
Reference & Ports & Users & Spatial dependence & Outage characterization\\
\midrule

Wong and Tong \cite{WongFAMA2022}
& Any $N$ & Any $U$
& Common-factor
& Exact outage characterization using aggregate interference\\

Wong \emph{et al.} \cite{WongSlowFAMA2023}
& Any $N$ & Any $U$
& Common-factor
& Analytical outage and bounds with explicit aggregate interference power\\

Xu \emph{et al.} \cite{Xu2024}
& Any $N$ & $U=2$
& Jakes
& Closed-form lower bound and approximations\\

Ram\'irez-Espinosa \emph{et al.} \cite{espin2024new}
& Any $N$ & Any $U$
& Block-correlation approximation
& Outage expressions, approximations, and bounds\\

Papazafeiropoulos \cite{Papazafeiropoulos2026}
& Any $N$ & Any $U$
& Correlated ports
& SIR statistics and rigorous outage bounds for multi-antenna FAMA\\

This work
& Any $N$ & $U\ge2$
& Arbitrary positive-definite $\bm R$
& Exact joint outage series with explicit $U-1$ interferers and
closed-form coupling terms\\

\bottomrule
\end{tabular}
\end{table*}

\rev{Two common-factor models are special cases. In the first \cite{WongFAS2021}, port 1 is the reference, and}
\begin{equation}
[{\bm R}]_{k\ell}=[{\bm R}]_{k1}[{\bm R}]_{1\ell},~\mbox{for }k,\ell\ge2~\mbox{and } k\neq\ell,
\label{eq:commonfactorcondition}
\end{equation}
with $[{\bm R}]_{kk}=1$. \rev{In the second \cite{WongFAMA2022,WongSlowFAMA2023,WongEL2022}, the reference is a virtual variable that is not a port, and all pairs of ports have the same correlation $\mu^2$, i.e., $[\bm R]_{k\ell}=\mu^2$ for $k\neq\ell$. This matrix does not satisfy \eqref{eq:commonfactorcondition}, which would require $\mu^2=\mu^4$.} In the $N=2$ case, the covariance descriptions coincide, whereas for $N>2$, \rev{both models are subclasses} of the arbitrary positive-definite $\bm R$ considered here. Therefore, the proposed framework directly accommodates the complete finite-dimensional Jakes' covariance matrix without imposing a common-factor structure.

\vspace{-2mm}
\subsection{Single-Port Beta-Prime Distribution}
For a single port, the desired power is unit-scale exponential, whereas the aggregate interference power is unit-scale gamma with shape parameter $L=U-1$. Consequently,
\begin{equation}
\gamma=\frac{X}{I}
\sim\operatorname{BetaPrime}(1,L),
\end{equation}
\rev{where $X$ and $I$ are the two powers, $\gamma$ is the SIR and $\operatorname{BetaPrime}$ is the beta-prime distribution,} and its CDF is given by
\begin{equation}
F_\gamma(t)
=
1-\frac{1}{(1+t)^L}.
\label{eq:comparison_single}
\end{equation}
With $L=U-1$, this is exactly the single-port result in \eqref{eq:single}.

Moreover, the beta-prime structure is also identified in the \rev{multi-antenna} FAMA analysis of \cite{Papazafeiropoulos2026}. In that work, the per-port SIR has parameters $(M_{\mathrm{eff}},L)$, where $M_{\mathrm{eff}}$ depends on the number of transmit antennas and the precoder. The single-antenna specialization $M_{\mathrm{eff}}=1$ therefore reduces precisely to \eqref{eq:comparison_single}. Thus, the marginal distribution obtained from the present Wishart formulation is consistent with the published multi-antenna FAMA result in their common parameter regime.

\vspace{-2mm}
\subsection{Independent-Port Result}
If the ports are all independent, i.e., $\bm R=\bm I_N$, then the desired and interference powers are independent across ports. Therefore, the ideal-port outage probability becomes
\begin{equation}
P_{\rm out}^{(N,U)}(t)
=
\prod_{k=1}^{N}\Prob(\gamma_k\leq t)
=
\left[
1-(1+t)^{-(U-1)}
\right]^N,
\label{eq:comparison_independent}
\end{equation}
which coincides with \eqref{eq:ind}.

For the $U=2$ case, \eqref{eq:comparison_independent} reduces to
\begin{equation}
P_{\rm out}^{(N,2)}(t)
=
\left(\frac{t}{1+t}\right)^N,
\label{eq:comparison_xu}
\end{equation}
which is the independent-port expression used as the closed-form lower benchmark in the two-user FAMA analysis of \cite{Xu2024}. In the notation commonly used in that work, the threshold is expressed in terms of an amplitude ratio $\tilde r$, so that $t=\tilde r^2$ and
\begin{equation}
P_{\rm out}^{(N,2)}
=
\left(\frac{\tilde r^2}{1+\tilde r^2}\right)^N.
\end{equation}
Thus, the published benchmark is recovered exactly from the proposed general result by setting $U=2$ and $\bm R=\bm I_N$.

\begin{figure}[t]
\centering
\includegraphics[width=\columnwidth]{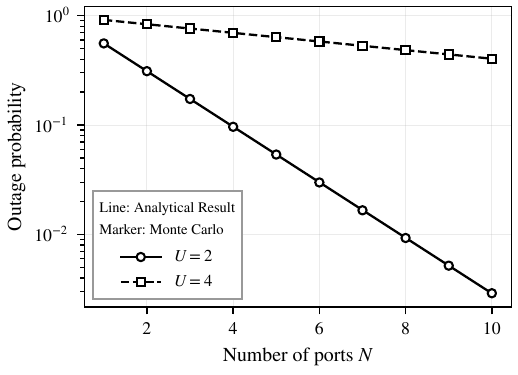}
\caption{Independent-port outage probability for $t=1$ dB. Lines show \eqref{eq:comparison_independent}; markers show Monte Carlo estimates.}
\label{fig:independentvalidation}
\end{figure}

In Fig.~\ref{fig:independentvalidation}, we provide an independent numerical check of this identity for two different user counts. The analytical curves are obtained directly from \eqref{eq:comparison_independent}, whereas the markers are generated from independent exponential desired powers and gamma-distributed interference powers.

\vspace{-2mm}
\subsection{Relation to the Approximations of Xu et al.~\cite{Xu2024}}
The system considered in \cite{Xu2024} coincides with the $U=2$ specialization of the present model when both desired and interfering links follow the same Jakes' covariance matrix. Nonetheless, the two analytical approaches are different. Paper \cite{Xu2024} first represents the correlated channel through its spatial eigenmodes and then introduces reduced channel models to obtain tractable multidimensional integrals and approximations. Thus, those expressions are not generally algebraically identical to \eqref{eq:main} for finite model-reduction order.

The present approach retains the complete covariance matrix through the coefficients $c_p(\bm n;\bm R,\bm W_s)$ and evaluates the original componentwise outage event as an exact convergent series. Hence, for $U=2$, the approximations in \cite{Xu2024} and the proposed series describe the same physical outage probability, but only the independent-port limit and the corresponding limiting cases above are expected to agree term by term. For a general Jakes-correlated array, numerical convergence of the approximations in \cite{Xu2024} toward \eqref{eq:main} constitutes a comparison of accuracy rather than an algebraic identity.

\begin{revised}
\subsection{Approximate Models Used for Comparison}\label{sec:models}
In Section~\ref{sec:bench} we compare the exact result with three approximate models, all of which replace $\bm R$ by a simpler matrix.

\emph{Constant correlation} \cite{WongSlowFAMA2023,WongEL2022}. Each port is the sum of an independent term and a virtual common term, so that all pairs of ports have the same correlation $\mu^2=2\int_0^1(1-x)J_0(2\pi Wx)\,dx$, the average of Jakes' correlation over the aperture \cite{WongEL2022}.

\emph{Block correlation} \cite{espin2024new}. There is one block for each eigenvalue of $\bm R$ above one, with correlation $0.97$ inside each block, as in \cite{espin2024new}. The block sizes are chosen so that the largest eigenvalues of the two matrices are close. Ports left over by the algorithm of \cite{espin2024new} are added one by one to the block with the smallest eigenvalue mismatch.

\emph{Eigenvalue-based approximations} \cite{Xu2024}, for $U=2$. The first one keeps a number $M$ of the largest eigenvalues of $\bm R$ and adds an independent term at each port to restore the unit power. The second one further replaces the $N$ ports by $N/N_{\rm b}$ independent ones, where $N_{\rm b}$ is the integer part of $1.52(N-1)/(2\pi W)$, but at least one. When $M$ is large enough it gives $P_{\rm out}\approx[t/(1+t)]^{N/N_{\rm b}}$.
\end{revised}

\vspace{-2mm}
\section{\rev{Dense Ports Under Exponential Correlation}}\label{sec:asymptotic-dense}
In this section, we investigate \rev{what happens when the number of candidate ports $N$ grows} while the normalized physical aperture $W$ remains unchanged. We focus on exponential spatial correlation, for which the Gaussian field has a Markov structure and the finite-port outage admits a separate exact representation. \rev{The analysis is exact for any finite $N$. The values for $N\to\infty$ in Section~\ref{sec:numdense} are numerical extrapolations.

The results of this section hold for exponential correlation only and should not be read as predictions for Jakes' model. A Jakes channel varies smoothly along the antenna, so that closely spaced ports are nearly copies of one another. The exponential model describes a rougher channel, which changes at arbitrarily small distances, so that new ports keep helping for longer. Dense ports under Jakes' model are treated by simulation in Section~\ref{sec:bench}.}

\vspace{-2mm}
\subsection{Exponential Correlation and Fixed-Aperture Scaling}\label{subsec:asym-exponential}
We now consider the exponential spatial covariance model
\begin{multline}
[\bm R_{\rm E}^{(N)}]_{k\ell}
=
r_N^{|k-\ell|},~\mbox{where }
r_N
=
\exp\!\left[-\frac{\rev{\alpha}W}{N-1}\right],
\label{eq:asym-exponential-covariance}
\end{multline}
\rev{where the subscript $\mathrm E$ stands for exponential, $r_N$ is the correlation between neighboring ports,} the aperture size $W$ is fixed as $N$ increases\rev{, and $\alpha>0$ is the decay constant of the correlation per wavelength, a property of the environment and not of the antenna. The results depend only on the product $\alpha W$.} In particular, the correlation between the two endpoints is $e^{-\rev{\alpha}W}$, independently of $N$. Consequently, $N\to\infty$ represents increasingly dense sampling of the same finite aperture.

With $L=U-1$, each desired or interfering channel follows the stationary complex Gaussian autoregression
\begin{equation}
\left\{\begin{aligned}
h_{k+1}&=r_Nh_k+\sqrt{b_N}\,\xi_k,\\
g_{u,k+1}&=r_Ng_{u,k}+\sqrt{b_N}\,\zeta_{u,k},
\end{aligned}\right.
\label{eq:asym-exponential-ar}
\end{equation}
where \rev{$\xi_k$ and $\zeta_{u,k}$ are the new random terms at each port and} $b_N=1-r_N^2$, for $k\geq1$, $u=1,\ldots,L$. Also, $h_1$, $g_{u,1}$, $\xi_k$, and $\zeta_{u,k}$ are mutually independent circularly symmetric complex Gaussian variables with distribution $\mathcal{CN}(0,1)$. As before, the outage event is $X_k\leq tI_k$ for every candidate port.

\vspace{-2mm}
\subsection{Finite-Port Formula without Unevaluated Integrals}\label{subsec:asym-exponential-series}
Let $r=r_N$, $b=1-r^2$, and $\vartheta=t/(1+t)$. \rev{Let $f_X(x'\mid x)$ be the PDF of the desired power $x'$ at a port given the power $x$ at the previous port, and $f_I(y'\mid y)$ the same for the interference powers $y'$ and $y$.} The Markov transition densities admit the expansions\rev{, which are the classical ones of exponentially correlated Rayleigh fading \cite{Karag2003Exp},}
\begin{equation}
f_X(x'\mid x)
=
e^{-(x'+r^2x)/b}
\sum_{n=0}^{\infty}
\frac{r^{2n}(xx')^n}{b^{2n+1}(n!)^2},
\label{eq:asym-exp-px-series}
\end{equation}
and
\begin{equation}
f_I(y'\mid y)
=
e^{-(y'+r^2y)/b}(y')^{L-1}
\sum_{m=0}^{\infty}
\frac{r^{2m}(yy')^m}
{b^{L+2m}m!\Gamma(L+m)}.
\label{eq:asym-exp-py-series}
\end{equation}
\rev{In \cite{Karag2003Exp} they give the CDF of one multivariate distribution, whereas here the desired and interfering powers are compared at every port.} Since all terms are nonnegative, termwise integration is justified by Tonelli's theorem. Defining\rev{, for integers $A,B\geq0$ and a number $d>0$,}
\begin{multline}
H_d(A,B)=\frac{A!\Gamma(L+B)}{d^{L+A+B+1}}\times\\
\sum_{j=A+1}^{A+L+B}\binom{A+L+B}{j}\vartheta^j(1-\vartheta)^{A+L+B-j},
\label{eq:asym-exp-H}
\end{multline}
and setting $n_0=n_N=m_0=m_N=0$, $\hat n_k=n_{k-1}+n_k$, $\hat m_k=m_{k-1}+m_k$, $d_1=d_N=1/b$, and $d_k=(1+r^2)/b$ for $2\le k\le N-1$, \rev{with summation indices $\bm n=(n_1,\ldots,n_{N-1})$ and $\bm m=(m_1,\ldots,m_{N-1})$,} the exact finite-$N$ outage probability is
\begin{multline}
P_{\rm out,E}^{(N,U)}(t;W)=\frac{1}{\Gamma(L)} \times\\
\sum_{\bm n,\bm m\in\mathbb N_0^{N-1}}\prod_{k=1}^{N-1}\frac{r^{2(n_k+m_k)}}{b^{L+1+2(n_k+m_k)}(n_k!)^2m_k!\Gamma(L+m_k)}\\
{}\times\prod_{k=1}^{N}H_{d_k}(\hat n_k,\hat m_k),~\mbox{for }N\ge2.
\label{eq:asym-exp-seriesv2}
\end{multline}

For dense ports ($r_N\to1$), the equivalent Markov recursion is more efficient numerically\rev{. Let $V_k(x,y)$ be the probability that $k$ consecutive ports fail, given the powers $x$ and $y$ at the first one, and let $\mathbf 1_{\{\cdot\}}$ be one if the condition holds and zero otherwise}: $V_1(x,y)=\mathbf 1_{\{x\le ty\}}$ and 
\begin{multline}
V_{k+1}(x,y)=\mathbf 1_{\{x\le ty\}}\times\\
\int_0^\infty\!\int_0^\infty
f_X(x'\mid x)f_I(y'\mid y)V_k(x',y')\,dx'\,dy',
\label{eq:asym-exp-recursion}
\end{multline}
yielding
\begin{equation}
P_{\rm out,E}^{(N,U)}
=
\int_0^\infty\!\int_0^\infty
e^{-x}\frac{y^{L-1}e^{-y}}{\Gamma(L)}
V_N(x,y)\,dx\,dy.
\label{eq:asym-exp-recursive-outage}
\end{equation}
The recursion is equivalent to \eqref{eq:asym-exp-seriesv2} and remains two-dimensional for any $N$. \rev{The integrals are computed by the trapezoidal rule on a uniform grid of the amplitudes $\sqrt x$ and $\sqrt y$, with a step proportional to the standard deviation $\sqrt{b/2}$ of the change between neighboring ports, and with end corrections at the edge $x=ty$, where $V_k$ is discontinuous, and at zero. The amplitudes are truncated at $5.6$ for $U=2$ and $6.2$ for $U=4$, where the neglected probability is below $10^{-13}$. The exact transition operator does not increase the largest error, so the error after $k$ steps is at most the sum of the errors of each step; empirically, two grids differ by at most $0.22\%$ (Section~\ref{sec:numdense}).} For $N=1$, we have
\begin{equation}
P_{\rm out,E}^{(1,U)}(t)=1-(1+t)^{-L}.
\end{equation}

\vspace{-2mm}
\section{Numerical Results}\label{sec:num}
In this section, we validate the analytical outage expression in \eqref{eq:main} and illustrate the effects of spatial correlation, number of users, number of candidate ports, and physical FAS size. The theoretical curves are obtained from \eqref{eq:main}, except those for different covariance matrices, from \eqref{eq:Psidiff}, and those of Fig.~\ref{fig:asym-exp-U2-U4}, from \eqref{eq:asym-exp-recursion}--\eqref{eq:asym-exp-recursive-outage}, while the Monte Carlo results are generated by drawing independent correlated Gaussian channel vectors with covariance matrix $\bm R$, namely, $\bm h=\bm A\bm z_h$ and $\bm g_u=\bm A\bm z_u$, where \rev{$\bm A$ is any matrix such that} $\bm A\bm A^H=\bm R$ and the entries of $\bm z_h$ and $\bm z_u$ are independent and identically distributed (i.i.d.) circularly symmetric complex Gaussian random variables with zero mean and unit variance, i.e., $\CN(0,1)$. Since the analysis is
interference limited and all links have the same average power, the value of $\Omega$ does not affect the SIR distribution.

\rev{The analytical curves use Theorem~\ref{th:single} with the scale in \eqref{eq:wopt} and the truncation order $K$ given below. Each Monte Carlo point uses $10^7$ independent realizations, except in Fig.~\ref{fig:users}, with $10^8$, in Fig.~\ref{fig:asym-exp-U2-U4}, and for $N\geq48$ in Fig.~\ref{fig:ports}, with at least $2\times10^6$. For an estimate $\hat P$ of the outage probability from $N_{\rm s}$ realizations, the $95\%$ confidence interval is $\hat P\pm1.96\sqrt{\hat P(1-\hat P)/N_{\rm s}}$. The lowest point of all figures, $\hat P=1.34\times10^{-5}$ in Fig.~\ref{fig:users}, has a relative half-width of about $5.4\%$. Error bars that are not visible are smaller than the markers. All run times refer to the same two-core computer.}

\subsection{\rev{Validation and Convergence}}\label{sec:conv}
\begin{figure}[t]
\centering
\includegraphics[width=\columnwidth]{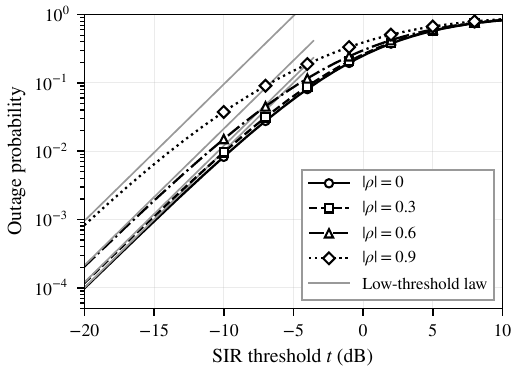}
\caption{Outage probability versus SIR threshold for $N=2$, $U=2$, and different correlation coefficients $\rho$. \rev{Black} curves denote the exact analytical result and markers denote Monte Carlo simulation. \rev{Gray lines: low-threshold law \eqref{eq:highsir}.}}\label{fig:validation}
\end{figure}

We first validate the analytical result in the two-port, two-user case, for which the exact closed-form result in \eqref{eq:2port} is available. Fig.~\ref{fig:validation} shows the outage probability as a function of the SIR threshold for several values of the correlation coefficient $\rho$. The analytical curves and Monte Carlo markers are virtually indistinguishable over the entire range. As expected, stronger spatial correlation reduces the diversity provided by port selection and thus increases the outage probability. \rev{At low thresholds all curves approach the law \eqref{eq:highsir}, with the same slope $N=2$.}

\begin{revised}
Fig.~\ref{fig:conv} shows how many terms the series needs. Up to $N=8$, $K=10$ gives a relative error below $10^{-4}$, even though $\rho_B=0.9996$ for $N=8$. For $N=10$, with $\rho_B=1-1.2\times10^{-7}$, the series at $K=14$ differs from the simulation by $0.09\%$, within its $95\%$ confidence interval (relative half-width $0.18\%$), and progresses slowly afterwards. Convergence is faster than $\rho_B$ suggests because the slow terms come from the small eigenvalues of $\bm R$, which contribute little to the channel powers. The bound \eqref{eq:errbound} is pessimistic, but it certifies, e.g., an absolute error below $2\times10^{-4}$ for $N=4$ and $K=30$. For many strongly correlated ports it is too large to be useful, and convergence is checked by increasing $K$.

\begin{figure}[t]
\centering
\includegraphics[width=\columnwidth]{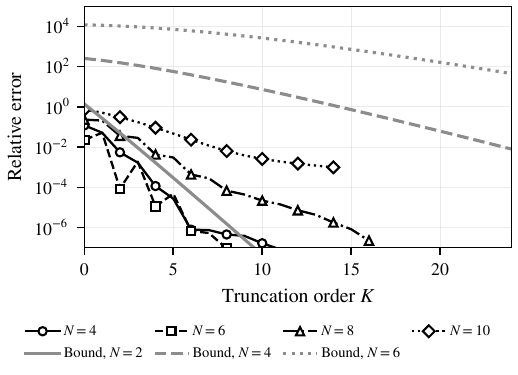}
\caption{\rev{Relative error of the truncated series versus the truncation order $K$, and guaranteed bound \eqref{eq:errbound} divided by the converged value (gray lines), for Jakes' correlation with $W=2$, $U=3$ and $t=0$~dB. The reference is the converged series, except for $N=10$, where it is a simulation with a confidence interval of $\pm0.2\%$.}}\label{fig:conv}
\end{figure}

Table~\ref{tab:cost} reports the parameters and the cost, with $P_K$ short for $P_{{\rm out},K}^{(N,U)}(t)$. The values of $K$ were chosen empirically, by increasing $K$ until $P_K$ stopped changing at the precision shown or the run time became too long, so that the table and the figures, computed in separate runs, may use different values. Up to six ports the series takes less than one second. For $N=10$ it takes $21$~s, against $5$~s for the simulation, so that ten ports is the practical limit of our implementation. For $W=0.3$, convergence is slow: $P_K=0.52014$, $0.52051$ and $0.52060$ for $K=60$, $120$ and $180$, and double precision fails beyond $K\approx190$.

\begin{table*}[!t]
\centering
\caption{\rev{Evaluation of the Exact Series and Comparison With Monte Carlo ($10^7$ Realizations), for $U=3$ and $t=0$ dB}}\label{tab:cost}
\begin{revised}
\setlength{\tabcolsep}{5pt}\footnotesize\begin{tabular}{@{}llcccccccc@{}}
\toprule
 & & & & & & & & \multicolumn{2}{c}{Computing time (s)}\\
\cmidrule(l){9-10}
Correlation & $N$ & $w^2$ & $\rho_B$ & $K$ & Number of terms & Series, $P_K$ & Monte Carlo ($95\%$ interval) & Series & Monte Carlo\\
\midrule
Jakes, $W=2$ & 2 & 1.000 & 0.158 & 10 & $77$ & 0.56484 & $0.56486\pm0.00031$ & $<0.1$ & 1.0\\
Jakes, $W=2$ & 4 & 0.942 & 0.543 & 20 & $14{,}882$ & 0.34151 & $0.34157\pm0.00029$ & $<0.1$ & 1.9\\
Jakes, $W=2$ & 6 & 1.015 & 0.623 & 20 & $475{,}804$ & 0.19256 & $0.19262\pm0.00024$ & 0.17 & 3.8\\
Jakes, $W=2$ & 8 & 0.987 & $1-4.3\times10^{-4}$ & 16 & $3{,}192{,}005$ & 0.14137 & $0.14132\pm0.00022$ & 2.3 & 4.1\\
Jakes, $W=2$ & 10 & 0.768 & $1-1.2\times10^{-7}$ & 14 & $21{,}527{,}039$ & 0.11303 & $0.11313\pm0.00020$ & 21.2 & 4.8\\
Jakes, $W=1$ & 6 & 0.880 & $1-1.0\times10^{-4}$ & 24 & $1{,}112{,}565$ & 0.26993 & $0.26987\pm0.00028$ & 0.53 & 2.9\\
Directional, complex & 4 & 0.786 & 0.985 & 60 & $805{,}810$ & 0.42582 & $0.42599\pm0.00031$ & 0.17 & 1.9\\
Jakes, $W=0.3$ & 4 & 0.630 & $1-6.6\times10^{-5}$ & 180 & $50{,}336{,}100$ & 0.52060 & $0.52089\pm0.00031$ & 11.1 & 2.3\\
\bottomrule
\end{tabular}
\end{revised}
\end{table*}
\end{revised}

\subsection{\rev{Effect of Users, Ports, Aperture and Covariance}}
\begin{figure}[t]
\centering
\includegraphics[width=\columnwidth]{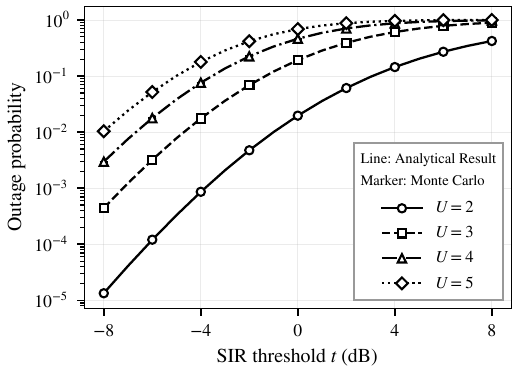}
\caption{Outage probability versus SIR threshold for $N=6$, $W=2$, and different numbers of users $U$ under Jakes correlation. \rev{Curves} denote \eqref{eq:main} and markers denote Monte Carlo simulation\rev{, with $95\%$ confidence intervals}.}\label{fig:users}
\end{figure}

We next investigate the impact of the number of simultaneously active users. Fig.~\ref{fig:users} considers $N=6$ ports and a normalized FAS aperture $W=2$ under the Jakes' model. Increasing $U$ produces a substantial outage penalty because the aggregate interference contains $U-1$ independent interfering components. This dependence is captured directly in \eqref{eq:main} through the Wishart DoF parameter $L=U-1$. The close agreement between analysis and simulation for all considered user counts also validates the arbitrary-$U$ formulation. \rev{The curves use $K=22$, with $\rho_B=0.62$.}

\begin{figure*}[t]
\centering
\includegraphics[width=\textwidth]{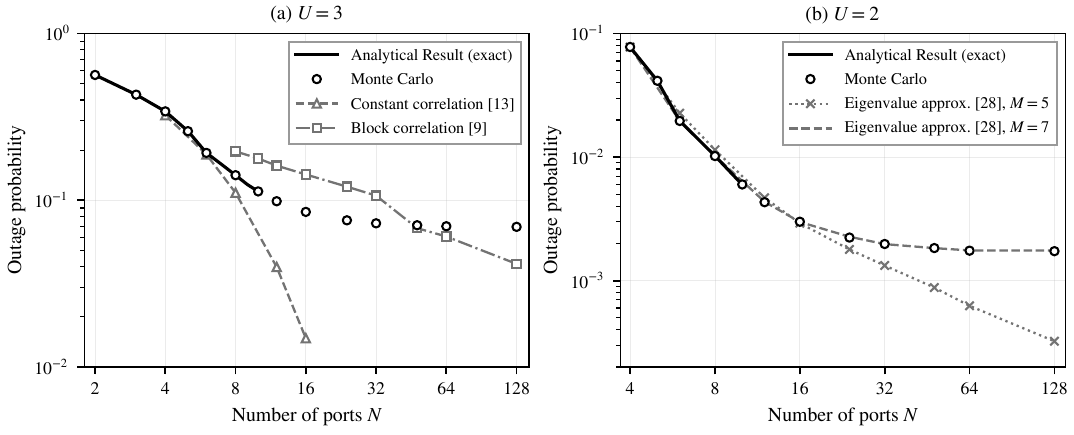}
\caption{Outage probability versus number of candidate ports $N$ for $W=2$ and an SIR threshold of $0$ dB under Jakes correlation\rev{: exact result \eqref{eq:main}, up to $N=10$, Monte Carlo simulation, up to $N=128$, and approximate models. (a)~$U=3$. (b)~$U=2$; the approximation of~\cite{Xu2024} applies only to this case.}}\label{fig:ports}
\end{figure*}

The effect of port density is studied in Fig.~\ref{fig:ports}. We consider $U=3$ users, a fixed normalized aperture $W=2$, and an outage threshold of $0$ dB \rev{(circles and solid line in Fig.~\ref{fig:ports}(a); the other curves are discussed in Section~\ref{sec:bench})}. The results show that as $N$ increases, the candidate ports sample the same physical aperture more densely. The outage probability therefore decreases and then approaches a saturation regime, because nearby ports become increasingly redundant. This experiment isolates the benefit of denser spatial sampling from the distinct benefit of enlarging the physical aperture. The gain is obtained without increasing the number of RF chains, since only one port is active at a time. \rev{The outage falls from $0.565$ for $N=2$ to $0.113$ for $N=10$, $0.073$ for $N=32$, $0.070$ for $N=64$ and $0.069$ for $N=128$, so that saturation occurs at $N$ of about $32$ to $64$. The analytical result, shown up to $N=10$ with $K$ from $40$ ($N=2$) to $18$ ($N=10$), follows the simulation.}

\begin{figure}[t]
\centering
\includegraphics[width=\columnwidth]{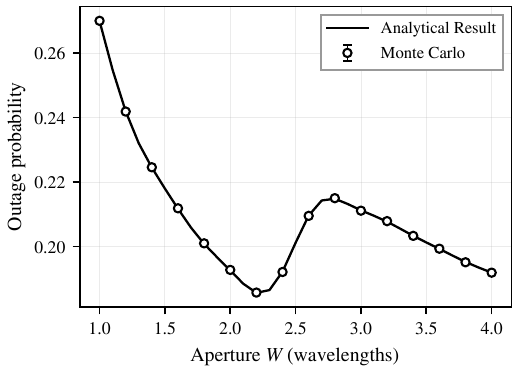}
\caption{Outage probability versus normalized FAS aperture length $W$ for $N=6$, $U=3$, and an SIR threshold of $0$ dB under the Jakes' correlation model. The solid curve denotes \eqref{eq:main} and markers denote Monte Carlo simulation.}\label{fig:aperture}
\end{figure}

To distinguish the physical size of the FAS from the number of candidate ports, in Fig.~\ref{fig:aperture}, we fix $N=6$ and vary the normalized aperture length $W$. The outage threshold is $0$ dB and $U=3$. The analytical curve is evaluated at closely spaced aperture values to reveal the dependence induced by the Jakes' covariance model. We see that overall, increasing the physical aperture reduces the strong spatial redundancy associated with compact FAS configurations and provides additional spatial diversity. The non-monotonic variations observed for larger $W$ result from the oscillatory structure of the Bessel correlation function in \eqref{eq:jakes}, rather than from a monotonic exponential decay of spatial correlation. Again, the analytical result is accurately reproduced by Monte Carlo simulation\rev{, with differences of at most $0.13\%$. The curve uses $K=22$, and $\rho_B$ goes from $1-1.0\times10^{-4}$ at $W=1$ down to $0.35$}.

\begin{figure}[t]
\centering
\includegraphics[width=\columnwidth]{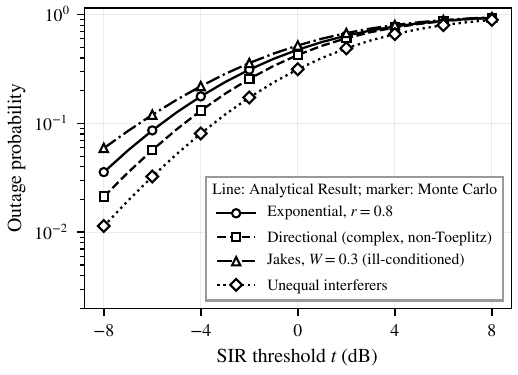}
\caption{Outage probability versus SIR threshold for \rev{$N=4$} and $U=3$ under different spatial covariance models\rev{, described in the text}. \rev{Curves denote the analytical result} and markers denote Monte Carlo simulation.}\label{fig:arbitraryR}
\end{figure}

Fig.~\ref{fig:arbitraryR} shows that the analytical framework is not restricted to the Jakes' model. \rev{We consider $N=4$, $U=3$ and four cases. i)~Exponential correlation, $[\bm R]_{k\ell}=0.8^{|k-\ell|}$. ii)~Directional scattering, with ports at $0$, $0.15$, $0.4$ and $1$ wavelength and angles of arrival concentrated around $60^\circ$ from the antenna axis (von Mises distribution of concentration $3$). This matrix is complex and not Toeplitz; e.g., $[\bm R]_{12}=0.84-0.35\mathrm j$. iii)~An ill-conditioned matrix, that of Jakes with $W=0.3$, for which $\lambda_{\min}=1.0\times10^{-4}$. iv)~Different covariance matrices: the desired signal as in ii) and two interferers arriving around $120^\circ$ and $150^\circ$, the latter with half of the power, computed with \eqref{eq:Psidiff}.} Though these models have different spatial dependence structures, the same analytical expression applies in all cases; only the prescribed covariance matrix is changed. \rev{With $K=30$ in i) and $K=90$ in ii) and iv), analysis and simulation differ by less than $0.5\%$ at all thresholds. In the ill-conditioned case, with $K=110$, the difference is $0.06\%$ at high thresholds and reaches $0.7\%$ at $-8$~dB.}

\begin{revised}
\subsection{Accuracy of Existing Approximations}\label{sec:bench}
Fig.~\ref{fig:ports} also shows the approximate models of Section~\ref{sec:models}, with the exact result as the reference, or the simulation for $N>10$. The block-correlation model was devised for dense ports and is plotted from $N=8$, where its number of blocks stabilizes at five. For fewer ports, it alternates between one and four blocks and the outage probability goes up and down with $N$, e.g., $0.50$, $0.65$ and $0.46$ for $N=4$, $5$ and $6$.

\emph{Constant correlation.} It is within $6\%$ of the exact value for up to six ports and $U=3$, but not beyond. With ten ports and $U=3$ it gives $0.066$ instead of $0.113$, an error of $-42\%$, and with $32$ ports it gives less than $10^{-3}$. Without the decay of the correlation with distance, each new port brings new information, and there is no saturation.

\emph{Block correlation.} This model is meant for dense ports. It is pessimistic for few of them, by $58\%$ for $N=10$ and $U=3$ and by $47\%$ for $N=32$, and reasonable for $48$ and $64$ ports, with errors of $-4\%$ and $-13\%$. With $128$ ports it becomes optimistic, $-40\%$, because the correlation of $0.97$ is too low for such close neighbors.

\emph{Eigenvalue-based approximations.} For $U=2$, the first approximation of \cite{Xu2024} is the most accurate of all. With $M=7$ eigenvalues its error is of about $1\%$ at most for all $N$. However, with $M=5$, the effective rank $2WN/(N-1)$ of \cite{Khammassi2023} rounded up, also quoted in \cite{Xu2024}, the error exceeds $-60\%$ for $N\geq64$: the discarded eigenvalues are small, but outage is a rare event and is sensitive to them. In \cite{Xu2024}, the larger value $M=10$ is used. The second approximation, a simple formula, is not plotted, because it is not a smooth function of $N$: as noted in \cite{Xu2024}, it jumps whenever the integer $N_{\rm b}$ changes. For $N=32$, $64$ and $128$, with $N_{\rm b}=3$, $7$ and $15$, it gives $0.0006$, $0.0018$ and $0.0027$, i.e., it increases with $N$, whereas the simulation gives $0.0020$, $0.0017$ and $0.0017$. The good agreement at $N=64$ is thus partly a coincidence.

\subsection{Dense Ports Under Exponential Correlation}\label{sec:numdense}
We first validate the three exact results of Section~\ref{sec:asymptotic-dense} against one another. For $N=3$, $U=2$, $\alpha W=3$ and $t=0$~dB, the series \eqref{eq:asym-exp-seriesv2}, the recursion \eqref{eq:asym-exp-recursion}--\eqref{eq:asym-exp-recursive-outage} and Theorem~\ref{th:single} all give $0.131458$, and the simulation gives $0.1316\pm0.0002$. For $U=4$ they all give $0.674140$, and the simulation $0.6741\pm0.0003$.
\end{revised}

\begin{figure*}[t]
\centering
\includegraphics[width=\textwidth]{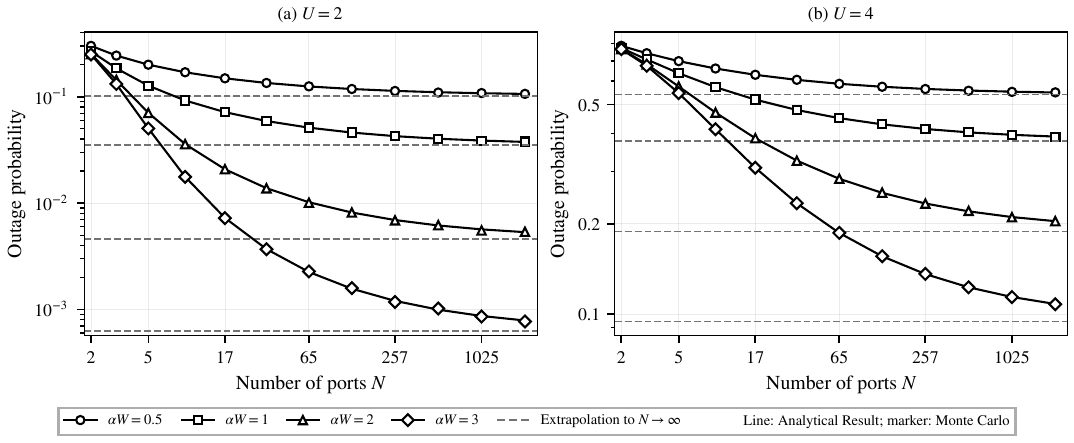}
\caption{Outage probability versus the number of candidate ports under exponential spatial correlation, for $t=1$ (0 dB), $U=2$ and $U=4$, and \rev{$\alpha W\in\{0.5,1,2,3\}$. Solid curves are obtained from \eqref{eq:asym-exp-recursion}--\eqref{eq:asym-exp-recursive-outage}, and markers are Monte Carlo estimates with $10^6$ to $4\times10^6$ realizations. Dashed lines are numerical extrapolations to $N\to\infty$ by \eqref{eq:extrap}.}}\label{fig:asym-exp-U2-U4}
\end{figure*}

Fig.~\ref{fig:asym-exp-U2-U4} illustrates the convergence obtained as the number of candidate ports increases\rev{, up to $N=2049$. The solid curves are obtained from \eqref{eq:asym-exp-recursion}--\eqref{eq:asym-exp-recursive-outage}, with grid steps of $0.5$ and $0.35$ standard deviations. The two differ by at most $0.22\%$, and the finer one is plotted. The markers are Monte Carlo estimates and agree with the curves.} The rapid initial reduction is a consequence of increasingly dense sampling of the same physical aperture, rather than an independent-port effect. For every fixed \rev{$\alpha W$}, the outage probability approaches a nonzero floor. Increasing \rev{$\alpha W$} reduces this floor because the exponential covariance decays more across the physical aperture. The $U=4$ curves are higher than their $U=2$ counterparts because the desired signal competes with $L=3$ interferers instead of one.

\begin{revised}
Even with a thousand ports, the curves have not reached their limits. The reason is the roughness of the exponential model: between two neighboring ports, the SIR may go up and come back unnoticed. The typical size of this unseen excursion is proportional to the square root of the spacing. The observed convergence is consistent with a leading correction proportional to $(N-1)^{-1/2}$, which motivates the extrapolation
\begin{equation}
P_{\rm out}\approx P_\infty+\frac{\chi_1}{\sqrt{N-1}}+\frac{\chi_2}{N-1},
\label{eq:extrap}
\end{equation}
in which the limit $P_\infty$ and the constants $\chi_1$ and $\chi_2$ are the solution of the three linear equations obtained by writing \eqref{eq:extrap} for $N=513$, $1025$ and $2049$, with the values of $P_{\rm out}$ given by the recursion. We stress that $P_\infty$ is a numerical extrapolation and not a closed-form limit. Fitting $N=257$, $513$ and $1025$ instead changes $P_\infty$ by at most $0.02\%$ for $U=4$, and by at most $0.2\%$ for $U=2$ and $\alpha W\leq2$ ($1.3\%$ for $\alpha W=3$). It can be checked independently for $U=2$, for which the limit is known from our study of fast FAMA \cite{FastFAMA}, since the two schemes have the same outage probability in this case. The extrapolated and the exact limits differ by at most $0.6\%$. The gap at $N=1025$ is still $39\%$ of the limit for $\alpha W=3$ and $U=2$, which explains why the simulated curves stay above the dashed lines.
\end{revised}

\vspace{-2mm}
\section{Further Discussion}
Our analysis has assumed interference-limited operation. With non-negligible normalized noise power $\nu$, the outage event becomes $P_{\rm out}=\Pr\{X_k\leq t(I_k+\nu),\,k=1,\ldots,N\}$; although the diagonal-Wishart expansion remains applicable, the scalar coupling integral no longer has the compact form obtained here. Extensions to non-Rayleigh fading\rev{, e.g., the generalized models of \cite{Bataineh2}}, imperfect channel estimation, and noisy regimes are left for future work.

\vspace{-2mm}
\section{Conclusion}
This paper developed an exact outage framework for slow FAMA under Rayleigh fading and $U-1$ co-channel interferers. By combining diagonal-Wishart Laguerre expansions with the closed-form scalar kernel $\mathcal J_{n,m}^{(L)}(t)$, the componentwise outage event has been transformed into a structured series, while retaining an arbitrary positive-definite covariance matrix $\bm R$. \rev{The sum over the interference terms was obtained in closed form, so that a single sum is truncated, with a guaranteed error bound.} The framework recovers the single-port, independent-port, and fully correlated limits. In the $U=2$ case, it further yields the beta-prime marginal SIR distribution and an elementary two-port expression. Numerical results confirmed the analysis and showed that outage improvement saturates once a fixed aperture is sampled densely. The proposed result provides an exact benchmark for approximate FAMA analyses, Monte Carlo simulations, and data-driven port-selection methods. \rev{Under Jakes' correlation, it showed that the constant-correlation model is too optimistic, the block-correlation model is useful only for a certain range of port densities, and the eigenvalue-based approximation is accurate if enough eigenvalues are kept.} In the fixed-aperture, asymptotic dense-port regime, we further considered exponential spatial correlation, for which the underlying Gaussian channel field admits a Markov representation. Remarkably, this property yields an exact finite-port series and an equivalent two-dimensional recursion, making the large-$N$ behavior numerically tractable. The \rev{numerical results indicate} that\rev{, under this model,} as the port grid becomes denser, the outage probability converges to a nonzero saturation floor determined by the physical aperture and the number of interfering users.

\appendices
\begin{revised}
\section{Proof of Proposition~\ref{prop:err}}\label{app:err}
The error is the sum of the terms of \eqref{eq:QS} with $|\bm n|>K$, over all sets $\mathcal S$. Consider a set with $j$ ports. We show that $|\psi_{\mathcal S}(\bm n)|\leq1$ and then bound the sum of the $|c_1(\bm n;\bm R,\bm W_s)|$.

\emph{Bound on $\psi_{\mathcal S}(\bm n)$.} A coefficient of a power series is an average of the function, with phase factors, over the circles $|x_k|=1$, and cannot exceed the largest magnitude of the function there. By \eqref{eq:lap}, $\Psi_{\mathcal S}=\mathbb E[e^{-tw^2\sum_{k\in\mathcal S}I_k/(1-x_k)}]$. On the circles, the real part of $1/(1-x_k)$ is $1/2$, which is positive, so that the exponential and its average are at most one in magnitude.

\emph{Bound on $c_1(\bm n;\bm R,\bm W_s)$.} We write this coefficient as a Gaussian average. Let $\bm a$ be a vector of $j$ independent $\CN(0,1)$ variables and $\bm b=\bm B_{\mathcal S}\bm a$, with entries $a_k$ and $b_k$, and let $^*$ be the complex conjugate. Then $\mathbb E[e^{\sum_k\tau_kb_ka_k^*}]=\det(\bm I_{\mathcal S}-\bm B_{\mathcal S}\bm T)^{-1}$, and comparing the coefficients with \eqref{eq:masterGeneratingFunction} gives
\begin{equation}
c_1(\bm n;\bm R,\bm W_s)=\mathbb E\Big[\prod_{k\in\mathcal S}\frac{(b_ka_k^*)^{n_k}}{n_k!}\Big].
\end{equation}
By the Cauchy-Schwarz inequality, its squared magnitude is at most the product of $\mathbb E[\prod_k|a_k|^{2n_k}/n_k!]=1$ and $\mathbb E[\prod_k|b_k|^{2n_k}/n_k!]$. The latter is the same kind of coefficient for the covariance matrix of $\bm b$, which is $\bm B_{\mathcal S}^2$. Its sum over all $\bm n$ with $|\bm n|=q$ is the coefficient of $x^q$ in $\det(\bm I_{\mathcal S}-x\bm B_{\mathcal S}^2)^{-1}$, which is at most $\binom{q+j-1}{j-1}\rho_B^{2q}$, since the eigenvalues of $\bm B_{\mathcal S}^2$ do not exceed $\rho_B^2$. There are $\binom{q+j-1}{j-1}$ vectors $\bm n$ with $|\bm n|=q$, and a second use of the same inequality gives
\begin{equation}
\sum_{|\bm n|=q}|c_1(\bm n;\bm R,\bm W_s)|\leq\binom{q+j-1}{j-1}\rho_B^{\,q}.
\end{equation}
Adding over $q>K$ and over the $\binom Nj$ sets of each size $j$ gives \eqref{eq:errbound}.\hfill\IEEEQED

\section{Derivation of \eqref{eq:2portt}}\label{app:2port}
For $N=2$ and $U=2$, the outage probability is $P_{\rm out}=1-Q_{\{1\}}-Q_{\{2\}}+Q_{\{1,2\}}$. A single port is good with probability $Q_{\{1\}}=Q_{\{2\}}=1/(1+t)$, by \eqref{eq:single}. It remains to find $Q_{\{1,2\}}$.

Let $\kappa =|\rho|^2$. Both eigenvalues of $\bm R$ are symmetric around one, so that $w=1$ in \eqref{eq:wopt}. The matrix $\bm B$ has zeros on its diagonal and $-\rho$, $-\rho^*$ outside, and $\det(\bm I_2-\bm B\bm T)^{-1}=1/(1-\kappa\tau_1\tau_2)$. Thus $c_1(n_1,n_2)=\kappa ^{n_1}$ if $n_1=n_2$, and zero otherwise. From \eqref{eq:QS}, $Q_{\{1,2\}}$ is $\sum_n\kappa^n\psi(n,n)$, where $\Psi$ is $\Psi_{\mathcal S}$ for $\mathcal S=\{1,2\}$ and $\psi(n,n)$ is the coefficient of $x_1^nx_2^n$ in
\begin{equation}
\Psi(x_1,x_2)=\frac{(1-x_1)(1-x_2)}{(1+t-x_1)(1+t-x_2)-t^2\kappa }.
\label{eq:psi2}
\end{equation}
To pick out only the terms with equal powers of $x_1$ and $x_2$, set $x_1=\sqrt{\kappa }\,e^{\mathrm j\phi}$ and $x_2=\sqrt{\kappa }\,e^{-\mathrm j\phi}$ and average over the angle $\phi$: unequal powers average to zero, and equal powers give $\kappa ^n$. With $A_1=(1+t)[1+t+\kappa (1-t)]$ and $A_2=2\sqrt{\kappa }$,
\begin{equation}
Q_{\{1,2\}}=\frac1{2\pi}\int_0^{2\pi}\frac{1+\kappa -A_2\cos\phi}{A_1-(1+t)A_2\cos\phi}\,d\phi.
\end{equation}
The numerator is the denominator divided by $1+t$, minus $t(1-\kappa )$. Using $\frac{1}{2\pi}\int_0^{2\pi}\frac{d\phi}{A_1-A_3\cos\phi}=\frac{1}{\sqrt{A_1^2-A_3^2}}$, with $A_3=(1+t)A_2$, and $A_1^2-A_3^2=(1+t)^2(1-\kappa )[(1+t)^2-\kappa (1-t)^2]$, we get
\begin{equation}
Q_{\{1,2\}}=\frac{1}{1+t}-\frac{t}{1+t}\sqrt{\frac{1-\kappa }{(1+t)^2-\kappa (1-t)^2}}.
\end{equation}
Substituting in $P_{\rm out}=1-\frac{2}{1+t}+Q_{\{1,2\}}$ gives \eqref{eq:2portt}.\hfill\IEEEQED
\end{revised}

\bibliographystyle{IEEEtran}

\end{document}